\documentclass[
reprint,
superscriptaddress,
amsmath,amssymb,
aps,
floatfix,
twocolumn
]{revtex4-2}

\usepackage{graphicx}
\graphicspath{{figures/}}
\usepackage{dcolumn}
\usepackage{bm}

\usepackage{hyperref}
\usepackage[dvipsnames]{xcolor}
\usepackage[normalem]{ulem}
\usepackage{placeins}
\hypersetup{
 colorlinks=true,
 linkcolor=Blue,
 citecolor=Blue,
 urlcolor=Blue
 }

\usepackage{color}
\usepackage{xfrac}
\usepackage{mathrsfs}

\def\bea{\begin{eqnarray}}
\def\eea{\end{eqnarray}}
\def\beq{\begin{equation}}
\def\eeq{\end{equation}}

\def\rv{\mathbf{r}}
\def\nv{\mathbf{n}}
\def\Fv{\mathbf{F}}
\def\vs{\mathbf{v}_{\rm shear}}

\begin{document}

\title{Polydispersity sets the yield threshold as activity carries it from glass to jamming}

\author{Amir Shee}
\email[]{amir.shee@uvm.edu}
\affiliation{Department of Physics, University of Vermont, Burlington, Vermont 05405, USA}

\author{Haicen Yue}
\email[]{haicen.yue@uvm.edu}
\affiliation{Department of Physics, University of Vermont, Burlington, Vermont 05405, USA}


\begin{abstract}
Dense active materials, from cell tissues to self-propelled colloids, switch between solid and fluid states, and their constituents are rarely equal in size. How the size distribution and activity together set the rheology of such a material has remained unclear. Using three-dimensional simulations of sheared active Brownian mixtures across the full plane of composition and size ratio and a wide range of self-propulsion strength, we show that the size distribution enters predominantly through the athermal jamming density, which is set by a single variable combining width and skewness. Measured from this density, the yield stresses and onsets of all mixtures nearly collapse at each activity. Activity carries the yield threshold from the thermal glass transition to beyond athermal jamming, crossing it at a P\'eclet number $\mathrm{Pe}_c\approx4$. We explain the universal yield stresses and onsets, as well as the crossover $\mathrm{Pe}_c$, with a microscopic cage-energy theory balancing free-volume caging and compressed-contact elasticity against thermal and active fluctuations. 
\end{abstract}

\maketitle

\section{Introduction}
How a dense active assembly switches between arrested and flowing states matters for tissue morphogenesis, wound healing and collective cell migration~\cite{Mongera2018, Poujade2007, Angelini2011}. In passive assemblies rigidity is set by density and temperature~\cite{Pusey1986, Liu2010, Berthier2011}, whereas self-propulsion shifts the glass transition and changes the shear flow curves~\cite{Marchetti2013, Bechinger2016, Berthier2013, Nandi2017, Wiese2023PRL, Shee2025}. Living active matter is heterogeneous in size~\cite{Puliafito2012, Gompper2025},
yet most active-glass studies use nearly monodisperse or weakly bidisperse
particles only to avoid crystallization~\cite{Ni2013, Berthier2014, Mandal2016, Wiese2023PRL}.
Size heterogeneity in self-propelled systems has been studied mainly for its effect on motility-induced phase separation~\cite{Dolai2018, Keta2022}. Where dense arrested states have been examined~\cite{Fily2014, Paoluzzi2022, Kumar2021}, the glass and jamming transitions are characterized only descriptively, through measured dynamics and structure, without a mechanism linking the size distribution to either transition. Moreover, it remains unclear how the effects of activity and of polydispersity on these transitions couple to each other.

Studies of polydisperse systems suggest that polydispersity acts differently near jamming and near the glass transition. At frictionless jamming its role is geometric: the size distribution sets how densely particles can pack, and the jamming density of packings quenched rapidly from random configurations follows from the width and skewness of the radius distribution alone~\cite{desmond2014influence}. Although the jamming density depends on the preparation protocol~\cite{Ozawa2017SciPost}, the size distribution enters the near-jamming equation of state only through the jamming density itself~\cite{Ogarko2012}. Near the glass transition the role of polydispersity is less clear. In polydisperse hard spheres the largest particles slow down and localize first while the smallest keep moving through the matrix they form, in simulations~\cite{Zaccarelli2015, Moreno2006JCP, Voigtmann2009PRL} and in confocal experiments~\cite{Heckendorf2017}, and the relaxation times of the smallest and largest particles separate by decades as the distribution widens~\cite{Pihlajamaa2023}. These size-resolved dynamics smear out the glass transition, but how they shift it remains less understood~\cite{Zaccarelli2015, Pihlajamaa2023}. Since self-propulsion can influence the glass transition by breaking cages~\cite{Mandal2016, Debets2021}, the effects of activity and polydispersity on the glass transition would be expected to couple in a complicated way in active systems. Meanwhile, increasingly persistent self-propulsion drives dense systems from glass-like toward jamming-dominated behavior~\cite{Wiese2023PRL, Pareek2026}, where polydispersity might enter only geometrically. Which picture governs size-heterogeneous active solids, and whether the answer changes with activity, is unknown.

Here we systematically study the steady-shear rheology of soft active Brownian particles~\cite{Wiese2023PRL} built from two size groups, varying the large-to-small size ratio and the small-particle fraction independently across the full plane of composition and size ratio.  We find solid-fluid-solid re-entrance driven by composition of small and large particles. This re-entrance is different from those observed in previous literature~\cite{Zaccarelli2004, Mayer2008NM}  that are attributed to a caging or depletion effect. At the activity studied here, it is captured by a switch of the load-bearing force network from large to small particles, and more generally originates from the non-monotonic dependence of packing efficiency on composition. In fact, the dependence of the steady-shear rheology on the size distribution is simple: polydispersity influences it predominantly through its effect on the athermal jamming density $\phi_J^{\mathrm{ath}}(\Lambda)$. Here $\Lambda$ combines the width and skewness of the size distribution in the same functional form as the random-close-packing relation of Desmond and Weeks~\cite{desmond2014influence}. Therefore, after shifting the volume fraction axis as $x=\phi-\phi_J^{\mathrm{ath}}(\Lambda)$, the yield-stress surfaces, steady shear flow curves, and glass and jamming transition onsets $\Delta\phi_{G,J}\equiv \phi_{G,J}-\phi_J^{\mathrm{ath}}(\Lambda)$ of different size distributions almost collapse and are only dependent on $\mathrm{Pe}$. That is, within the weak-to-intermediate polydispersity and moderate activity studied here, polydispersity does not add a new axis to the rheological phase diagram: its effect on steady-shear rheology is absorbed by a shift of the packing-fraction axis by $\phi_J^{\mathrm{ath}}(\Lambda)$. We formulate a microscopic cage-energy theory that balances free-volume cage energy and compressed-contact elasticity energy against thermal and active fluctuations. This balance predicts the onset and locates the crossover where the two energies are equal, and the residual energy beyond the onset gives a unified constitutive law for the yield stress. It also explains why the effects of $\Lambda$ and $\mathrm{Pe}$ decouple, and where this decoupling fails. 

\section{Results}
\label{sec:results}

\subsection{Composition alone drives a re-entrant solid--fluid--solid crossover}
\begin{figure}[!t]
\begin{center}
\includegraphics[width=\linewidth]{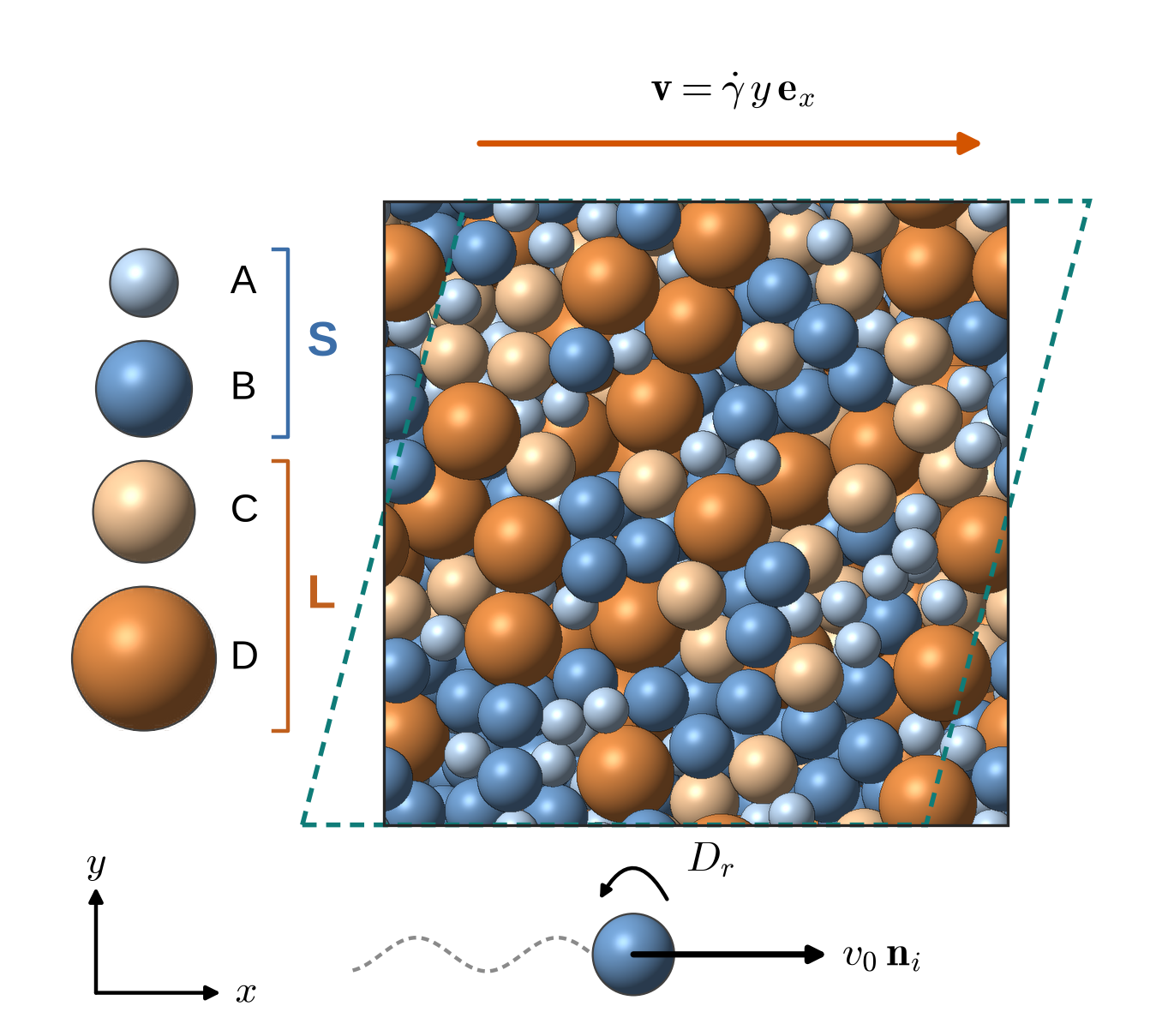}
\caption{\textbf{Model system.} $\phi=0.69$, $\mathrm{Pe}=10$. Four-component mixture (small S: A, B; large L: C, D, to scale at $\beta=1.50$) under simple shear, $\mathbf{v}=\dot{\gamma}y\,\mathbf{e}_{x}$, with Lees--Edwards boundaries (pre-shear configuration at $\alpha=0.70$, $\beta=1.50$). Bottom: self-propulsion at speed $v_0$ along $\mathbf{n}_i$ with rotational diffusion $D_r$. }
\label{fig1}
\end{center}
\end{figure}

We simulate $N$ active Brownian particles (ABPs) in a three-dimensional periodic box, with a short-range soft repulsion, overdamped dynamics, identical propulsion speed, mobility and rotational diffusion, and no hydrodynamic interactions (Fig.~\ref*{fig1}, Appendix~\ref{app:methods_main}). A fraction $\alpha=N_{\rm S}/N$ of the particles are small (S) and $1-\alpha$ are large (L), with radius ratio $\beta=R_{\rm L}/R_{\rm S}$. Each group is split into two radii with ratio $\sqrt{2}$ such that the limits of $\alpha=0$, $1$ and $\beta=1$ recover the typical bidisperse setup~\cite{Ikeda2012PRL,Wiese2023PRL,Shee2025}. We impose simple shear at rate $\dot\gamma$ with Lees--Edwards boundary conditions~\cite{Lees1972, Allen2017}. We fix the P\'eclet number $\mathrm{Pe}=v_0/(a_0D_r)$, which sets the strength of self-propulsion (Appendix~\ref{app:methods_main}), at $\mathrm{Pe}=10$ and the packing fraction at $\phi=0.69$, slightly above the glass transition $\phi\approx0.68$ of the bidisperse ($\beta=1$) version of the same active system~\cite{Wiese2023PRL, Shee2025}. We then measure the steady-shear rheology at 99 compositions spanning the $(\alpha,\beta)$ plane, with $\alpha=0.1$--$0.9$ and $\beta=1.0$--$2.0$ in steps of $0.1$. We classify arrest operationally by the low-shear stress statistics and the yield stress.

\begin{figure*}[!t]
\begin{center}
\includegraphics[width=\linewidth]{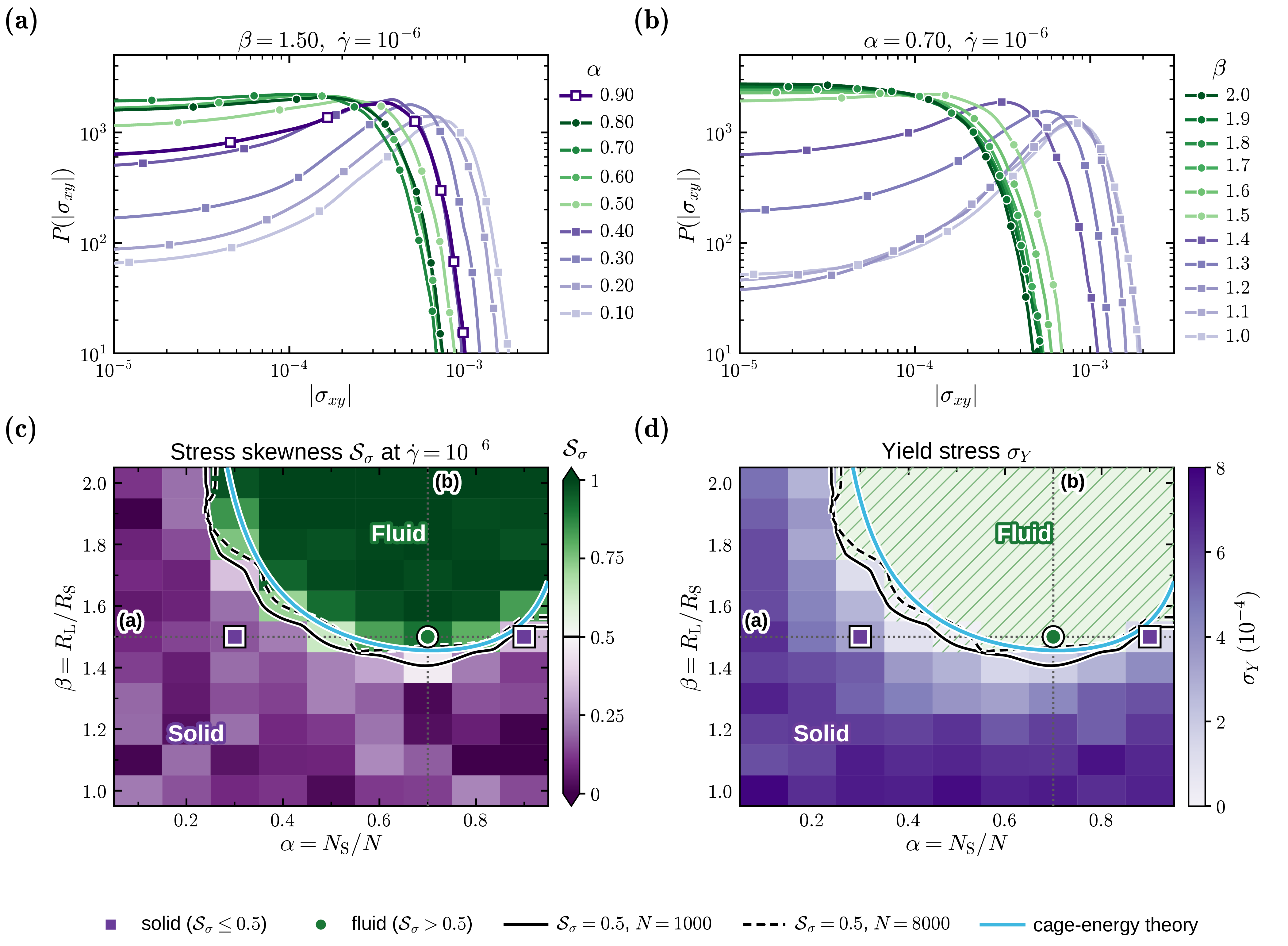}
\caption{\textbf{Re-entrant solid--fluid--solid crossover.} All panels: $\phi=0.69$, $\mathrm{Pe}=10$. Purple squares mark solid ($\mathcal{S}_\sigma\le0.5$) and green circles fluid ($\mathcal{S}_\sigma>0.5$). (a,b)~PDFs of $|\sigma_{xy}|$ at $\dot{\gamma}=10^{-6}$ along (a)~$\beta=1.50$ (open squares: re-entrant solid at $\alpha=0.90$) and (b)~$\alpha=0.70$. (c)~Stress skewness $\mathcal{S}_\sigma$. Solid (dashed) contours mark $\mathcal{S}_\sigma=0.5$ at $N=1000$ ($N=8000$). Dotted lines mark cuts (a,b) and symbols mark states (Fig.~\ref*{fig3}(a)). (d)~Herschel--Bulkley yield stress $\sigma_Y$ ($\dot\gamma=10^{-6}$--$10^{-2}$). Hatched pale-green cells are fluid ($\mathcal{S}_\sigma>0.5$) and have no resolved yield stress. Black contours are as in (c). In (c,d), the cyan curve is the analytic solid--fluid boundary of the cage-energy theory of Sec.~\ref{sec:activity}, $\phi_J^{\mathrm{ath}}(\Lambda)+\Delta\phi_G^{\mathrm{th}}=0.69$ with the onset shift $\Delta\phi_G^{\mathrm{th}}$ of Eq.~\eqref{eq:cage}.}
\label{fig2}
\end{center}
\end{figure*}
Under weak driving, $\dot{\gamma}=10^{-6}$, the distribution of the magnitude of the instantaneous shear stress (Fig.~\ref*{fig2}(a,b)), $|\sigma_{xy}|$, reports whether the system stays arrested or explores flowing microstates~\cite{Shee2025}. Its skewness $\mathcal{S}_\sigma$ is close to zero for narrow fluctuations about a finite mean stress and close to unity when the mean stress is small compared with its fluctuations, and we take $\mathcal{S}_\sigma=0.5$ as the solid--fluid separator (Appendix~\ref{app:methods_main}; Supplemental Material~\cite{SI2026}, Sec.~I). The skewness map reveals a fluid window ($\mathcal{S}_\sigma>0.5$) at intermediate and high $\alpha$ and large $\beta$, bounded by arrested regions (Fig.~\ref*{fig2}(c)). The yield stress $\sigma_Y$ map (Fig.~\ref*{fig2}(d)), obtained by Herschel--Bulkley fits~\cite{HerschelBulkley1926, Bonn2017} of the flow curves over the five rates $\dot\gamma=10^{-6}$--$10^{-2}$ (Appendixes~\ref{app:methods_main} and~\ref{app:fits}), gives the same fluid window with boundary identified by $\sigma_Y=10^{-6}$. The boundaries are also obtained in a larger system ($N=8000$) showing consistent results. 
Both maps reveal a non-monotonic rigidity, a solid--fluid--solid re-entrance, along the constant-$\beta$ direction. Specifically, along $\beta=1.50$ the stress PDF is peaked at high stress for small $\alpha$, broadens and moves to low stress at intermediate $\alpha$, and returns to arrest at the largest $\alpha$. Such re-entrance does not occur along the constant-$\alpha$ direction (Fig.~\ref*{fig2}(b)).

\subsection{\texorpdfstring{Rigidity follows the load-bearing backbone}{Rigidity follows the load-bearing backbone}}
\begin{figure*}[!t]
\begin{center}
\includegraphics[width=\linewidth]{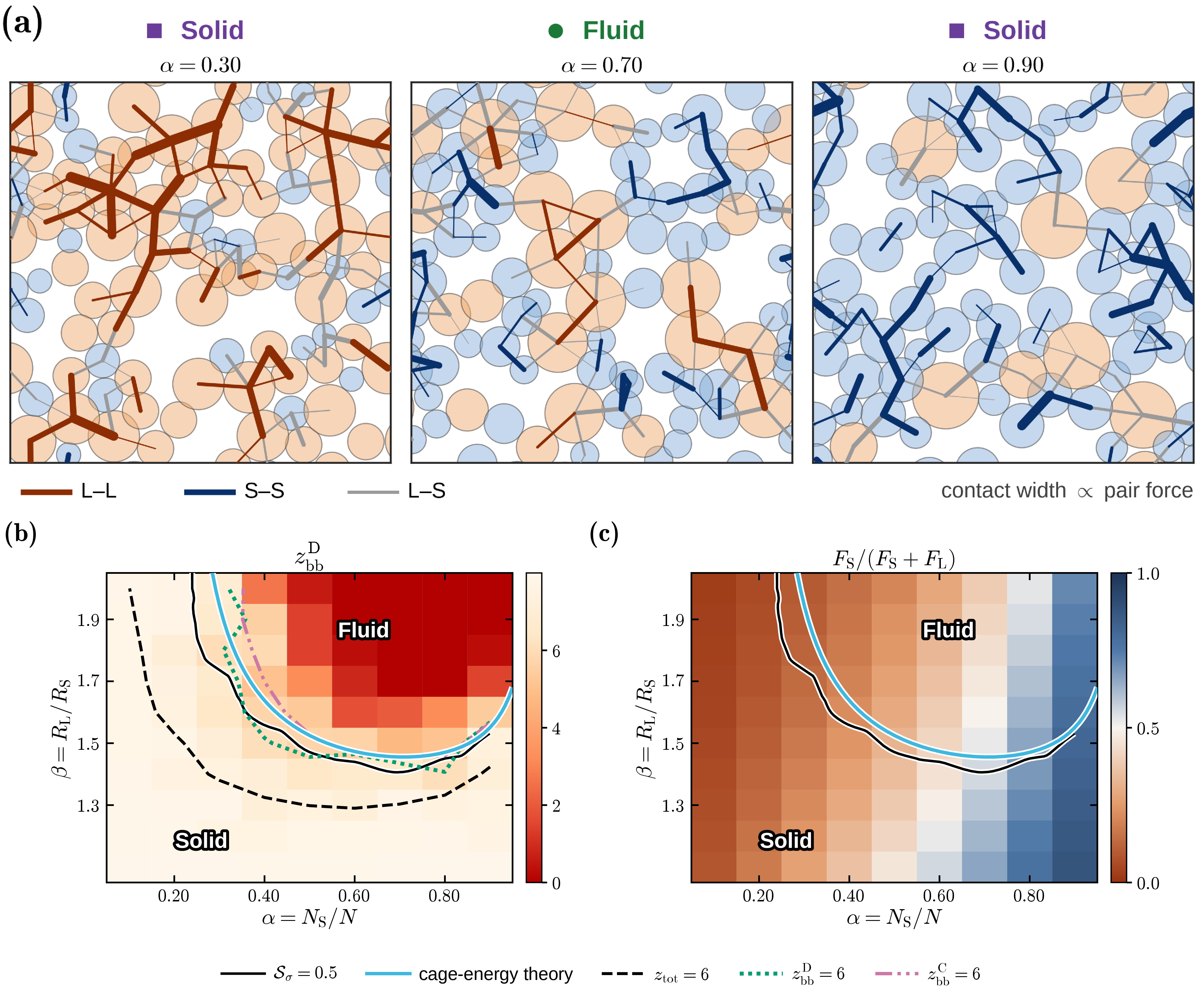}
\caption{\textbf{Contact-network signatures of the re-entrant crossover.} All panels: $\phi=0.69$, $\mathrm{Pe}=10$. Purple squares mark solid ($\mathcal{S}_\sigma\le0.5$) and green circles fluid ($\mathcal{S}_\sigma>0.5$). (a)~Pre-shear mid-plane slices (thickness $2R_0$) at $\beta=1.50$ for $\alpha=0.30$, $0.70$, $0.90$, with bond width proportional to pair force on one shared scale. (b,c)~Heat maps in the $(\alpha,\beta)$ plane. Panels (b,c) also use the pre-shear configurations. (b)~Backbone coordination $z^{\mathrm{D}}_{\mathrm{bb}}$ after iterative rattler removal (Appendixes~\ref{app:methods_main} and~\ref{app:network}; counting rules in Fig.~\ref{figB1}). The contours are green dotted for $z^{\mathrm{D}}_{\mathrm{bb}}=6$, pink dash-dotted for $z^{\mathrm{C}}_{\mathrm{bb}}=6$ (contact counting alone) and dashed for the total coordination $Z=6$ [Eq.~\eqref{eq:coord}]. (c)~Small-particle share of the contact force, $F_{\mathrm{S}}/(F_{\mathrm{S}}+F_{\mathrm{L}})$, Eq.~\eqref{eq:species}. Both heat maps show $\mathcal{S}_\sigma=0.5$ (black solid) and the cage-energy theory boundary of Fig.~\ref*{fig2}(c,d) (cyan).}
\label{fig3}
\end{center}
\end{figure*}
\begin{figure*}[!t]
\begin{center}
\includegraphics[width=\linewidth]{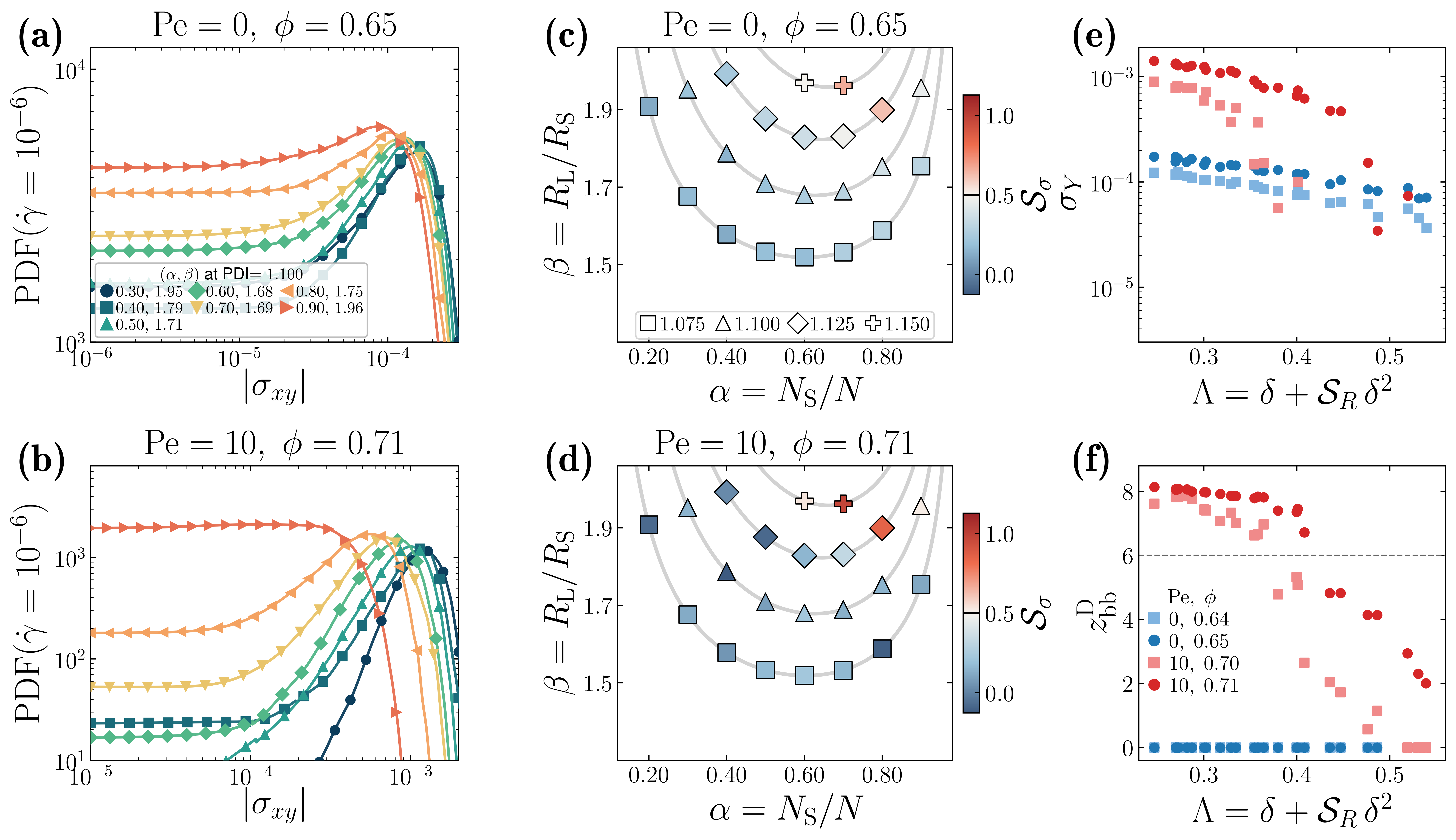}
\caption{\textbf{Activity amplifies the dependence of the mechanical state on composition and size ratio.} Passive mixtures have $\mathrm{Pe}=0$ and active ones $\mathrm{Pe}=10$, with $N=1000$. (a,b)~PDFs of $|\sigma_{xy}|$ at $\dot\gamma=10^{-6}$ for (a)~passive mixtures at $\phi=0.65$ and (b)~active mixtures at $\phi=0.71$, all at $\mathrm{PDI}=1.100$, for the number fractions $\alpha$ and size ratios $\beta$ in the legend. (c,d)~$\mathcal{S}_\sigma$ at $\dot\gamma=10^{-6}$ in the $(\alpha,\beta)$ plane for the four equal-PDI sets (marker shape) for (c)~the passive and (d)~the active states of (a,b). Grey curves mark constant PDI and the color-bar line marks $\mathcal{S}_\sigma=0.5$. (e)~Yield stress $\sigma_Y$ versus $\Lambda$ for 26 mixtures: passive at $\phi=0.64$, $0.65$ and active at $\phi=0.70$, $0.71$ (solid states only). (f)~Backbone coordination $z^{\mathrm{D}}_{\mathrm{bb}}$ versus $\Lambda$ for the same mixtures before shear. The dashed line marks the isostatic value 6.}
\label{fig4}
\end{center}
\end{figure*}

\begin{figure*}[!t]
 \centering
 \includegraphics[width=\linewidth]{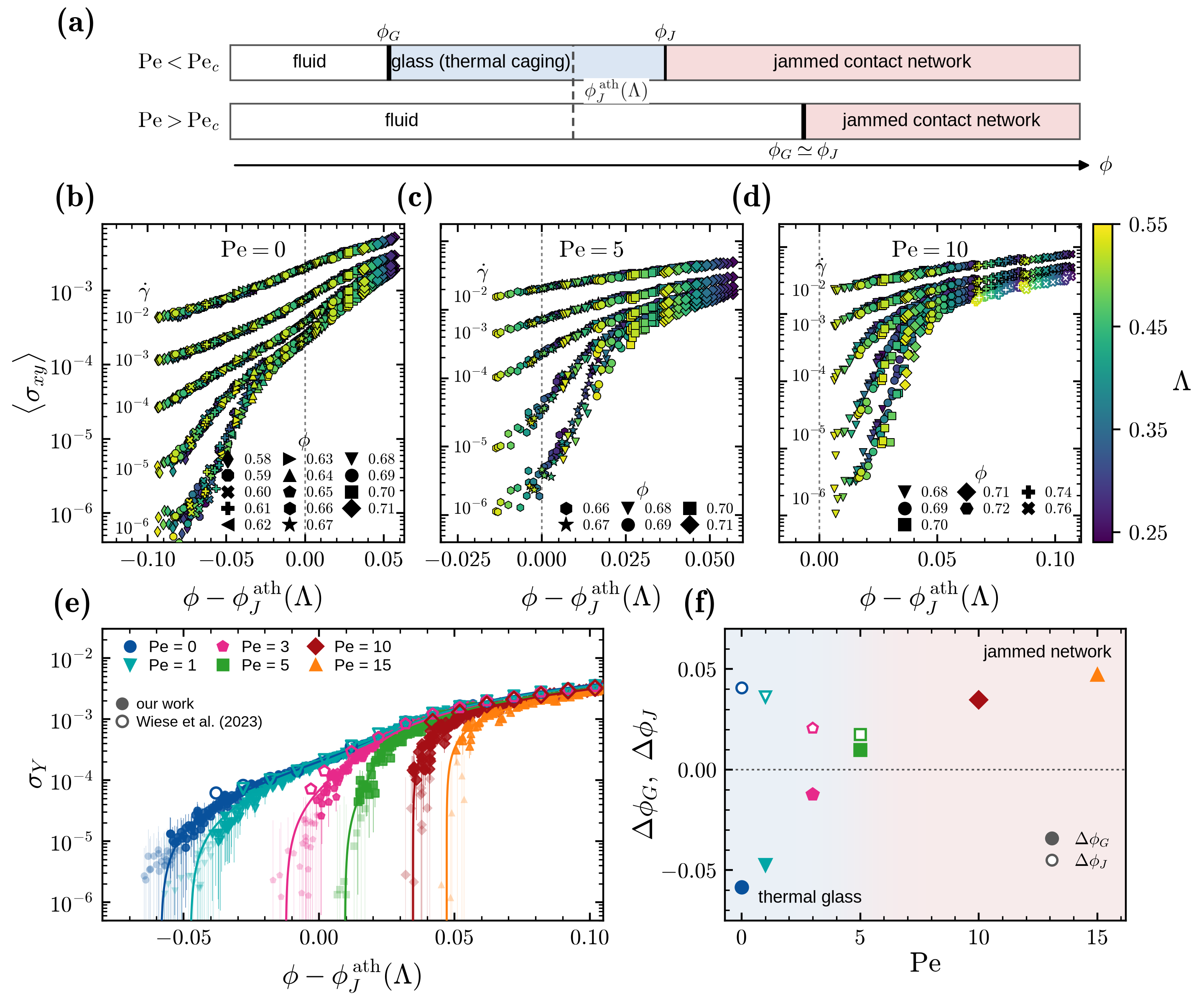}
 \caption{\textbf{Activity shifts the yield threshold density beyond athermal jamming.} (a)~Schematic. For $\mathrm{Pe}<\mathrm{Pe}_c$, $\phi_G<\phi_J^{\mathrm{ath}}(\Lambda)<\phi_J$, whereas for $\mathrm{Pe}>\mathrm{Pe}_c$ the glass onset lies above $\phi_J^{\mathrm{ath}}(\Lambda)$, and well above $\mathrm{Pe}_c$ both onsets approximately merge. (b--d)~Shear stress $\langle\sigma_{xy}\rangle$ versus $x=\phi-\phi_J^{\mathrm{ath}}(\Lambda)$ at (b)~$\mathrm{Pe}=0$, (c)~$5$ and (d)~$10$, for $\dot\gamma=10^{-6}$--$10^{-2}$ (bottom to top). Symbols denote $\phi=0.58$--$0.76$ and colors $\Lambda$. Open symbols have fewer than five realizations. Dashed line, $x=0$. (e)~Yield stress $\sigma_Y$ versus $x$ for $\mathrm{Pe}=0$--$15$ (light where below its standard error) and Eq.~\eqref{eq:unified} (curves). Open symbols, data of Wiese \textit{et~al.}~\cite{Wiese2023PRL} at $\mathrm{Pe}=0$, $1$, $3$ and $10$ against $\phi-\phi_J^{\mathrm{ath}}$, without vertical rescaling (Appendix~\ref{app:methods_main}). (f)~Glass shift $\Delta\phi_G$ (filled symbols) and jamming shift $\Delta\phi_J$ (open symbols) versus $\mathrm{Pe}$. At $\mathrm{Pe}=10$ and $15$ the two onsets merge and a single symbol is shown. The dotted line marks $\Delta\phi_G=\Delta\phi_J=0$, that is, $\phi_J^{\mathrm{ath}}(\Lambda)$. The background shading changes gradually from a thermally stabilized glass (light blue) at low $\mathrm{Pe}$ to a compressed jammed contact network (light red) at high $\mathrm{Pe}$, with the quantitative crossover defined and calculated later.}
  \label{fig5}
\end{figure*}

Composition-driven re-entrance is known in passive size-asymmetric mixtures: adding a small, fast component can melt a glass and, at higher concentration, re-vitrify it, through depletion-induced softening or attraction and the resulting change in caging dynamics~\cite{Zaccarelli2004, Mayer2008NM}. Here, for the active system at $\mathrm{Pe}=10$, the arrested states lie in the jammed regime~\cite{Wiese2023PRL}. Our data are consistent with this jamming picture: with either rattler-removal criterion, local stability~\cite{Donev2004} or contact counting alone (Appendixes~\ref{app:methods_main} and~\ref{app:network}), the backbone coordination falls to the frictionless isostatic value $z_{\mathrm{bb}}=2d=6$~\cite{Ohern2003, vanHecke2010} along the fluid-to-solid boundary, to within one grid spacing (Fig.~\ref{fig3}(b)). These criteria were developed for jamming in athermal packings. For our soft active particles they are not a rigorous test, but they show that jamming-like constraint counting underlies the onset of rigidity. Within this jammed regime, we show that the re-entrance is explained instead by a transition in which species carries the load. Pre-shear contact networks along $\beta=1.50$ illustrate this (Fig.~\ref{fig3}(a), bond width proportional to pair force): at $\alpha=0.30$ the solid is held by extended, strongly loaded chains of large--large contacts. At $\alpha=0.90$ the second solid is held instead by strongly loaded small--small chains. In the fluid at $\alpha=0.70$ between them the force network is fragmented, with only short, weakly loaded chains of either species. The shares of the contact force and of the yield stress carried by the small particles, with cross-species bonds shared equally (Eq.~\eqref{eq:species}), quantify this transition as $\alpha$ increases (Fig.~\ref{fig3}(c) and Fig.~S2(c)). Connectivity alone does not set rigidity: the large-particle contact network still spans the box throughout most of the fluid region (Supplemental Material~\cite{SI2026}, Fig.~S3(d)), as expected from the distinction between connectivity and rigidity~\cite{Shen2012}. In summary, the fluid regime of the re-entrance coincides with the range of $\alpha$ in which the large-particle network has lost its load-bearing backbone before the small-particle network has built one. At equal number the large particles fill $\beta^3$ times more volume, so they sustain a load-bearing network up to $\alpha$ well above $0.5$, and the rigidity map is not symmetric about $\alpha=0.5$.

\subsection{\texorpdfstring{Width and skewness of the size distribution order rigidity}{Width and skewness of the size distribution order rigidity}}
\label{sec:fixedpdi}
We now ask which features of the size distribution determine the rigidity of the mixture, starting from its lowest moments. The width of the distribution, measured by the polydispersity index $\mathrm{PDI}=\langle R^2\rangle/\langle R\rangle^2$ of the particle radii $R$, a ratio of the second moment to the squared first moment, does not: mixtures of equal PDI can be solid or fluid. We show this by measuring $\mathcal{S}_\sigma$ along four contours of constant PDI in the $(\alpha,\beta)$ plane (Supplemental Material~\cite{SI2026}, Table~S1 and Sec.~II), for active ($\mathrm{Pe}=10$) and passive ($\mathrm{Pe}=0$) mixtures (Fig.~\ref{fig4}(c,d)), with the shear-stress distributions along the $\mathrm{PDI}=1.100$ contour in Fig.~\ref{fig4}(a,b). To compare the active and passive systems fairly, we place them at the same distance from yielding rather than at the same packing fraction. At $\phi=0.71$ (active) and $\phi=0.65$ (passive) the flow curves are equally close to a low-shear stress plateau: the median ratio $\sigma_{xy}(\dot\gamma=10^{-6})/\sigma_{xy}(\dot\gamma=10^{-5})$ is about $0.8$ in both, where a plateau gives $1$ and a Newtonian fluid $0.1$. At a common packing fraction the active mixtures would lie much closer to flow. At equal distance from yielding, the comparison shows that the variation along a constant-PDI contour is much stronger in the active system, both in the change of shape of the stress distribution (Fig.~\ref{fig4}(a,b)) and in the contrast of $\mathcal{S}_\sigma$ (Fig.~\ref{fig4}(c,d)).

Adding the third moment, through the skewness of the radius distribution, does describe the rigidity of the system well. To second order in the width of the size distribution, the random-close-packing fraction of polydisperse spheres takes the form $\phi_{\mathrm{RCP}}=a+b\,(\delta+k_s\,\mathcal{S}_R\delta^2)$, where $\delta=\sqrt{\mathrm{PDI}-1}$ is the relative width of the radius distribution, $\mathcal{S}_R$ its skewness, $\mathcal{S}_R=\langle(R-\langle R\rangle)^3\rangle/\langle(R-\langle R\rangle)^2\rangle^{3/2}$, and $k_s\approx1.3$~\cite{desmond2014influence}. We fix the relative weight of the two terms with our own packings. The athermal jamming density $\phi_J^{\mathrm{ath}}$, at which the same configurations, relaxed by energy minimization at zero temperature and zero activity, first jam (Appendixes~\ref{app:methods_main} and~\ref{app:lambda}), follows the same form with $k_s\approx0.9$ across 125 mixtures (Appendix~\ref{app:lambda}). We therefore set $k_s=1$ and define the size-distribution parameter $\Lambda\equiv\delta+\mathcal{S}_R\delta^2$. It gives $\phi_J^{\mathrm{ath}}(\Lambda)=0.6359+0.070\,\Lambda$ with a root-mean-square deviation of $0.0014$. We then test this geometric parameter on the rheology and find that it also determines the yield stress well: the yield stresses of mixtures with different $\alpha$, $\beta$ follow smooth trends in $\Lambda$, one for each $\mathrm{Pe}$ and $\phi$ (Fig.~\ref{fig4}(e)). Besides the yield stress, $\Lambda$ also orders the backbone coordination $z^{\mathrm{D}}_{\mathrm{bb}}$ of the pre-shear configurations (Fig.~\ref{fig4}(f)). In the active mixtures it decreases with $\Lambda$ and falls below the isostatic value $6$ in the range of $\Lambda$ where the yield stress drops, and this range moves to larger $\Lambda$ as $\phi$ increases. The passive mixtures, by contrast, have no rigid backbone yet carry a small yield stress of order $\rho k_BT$ ($\rho$ number density, $k_BT$ thermal energy), an entropic yield stress of caged particles~\cite{Ikeda2012PRL, Ikeda2013}. The passive mixtures shown here are thus in the glass regime, not the jamming regime. Surprisingly, their yield stress, which originates from caging, is nevertheless also ordered by the geometric parameter $\Lambda$.

\subsection{\texorpdfstring{Polydispersity influences rigidity through athermal jamming}{Polydispersity influences rigidity through athermal jamming}}
Although $\Lambda$ orders rigidity, the form of this dependence is not yet clear. Since the dependence of the athermal jamming density on $\Lambda$ is known, $\phi_J^{\mathrm{ath}}(\Lambda)=0.6359+0.070\,\Lambda$, we ask what dependence remains once it is taken out, that is, how rigidity, measured by the shear stress at each shear rate and by the yield stress, depends on the distance $x\equiv\phi-\phi_J^{\mathrm{ath}}(\Lambda)$ from athermal jamming, and how activity, through $\mathrm{Pe}$, changes this remaining dependence. Plotted against $x$, the shear stresses of mixtures with different $\Lambda$ fall onto a single curve at each $\mathrm{Pe}$ and $\dot\gamma$, so the shear stress is nearly insensitive to $\Lambda$ once $\phi_J^{\mathrm{ath}}(\Lambda)$ is taken out (Fig.~\ref{fig5}(b--d)). The effects of polydispersity and of activity therefore decouple: $\Lambda$ enters through $\phi_J^{\mathrm{ath}}(\Lambda)$, and $\mathrm{Pe}$ through the remaining dependence on $x$.

Passive mixtures yield below $\phi_J^{\mathrm{ath}}(\Lambda)$ without a backbone, with a yield stress set by caging, whereas active ones at $\mathrm{Pe}=10$ require a compressed backbone above it. To describe both in one framework, with a glass onset and a jamming onset, we adapt the empirical soft-sphere form of Ref.~\cite{Ikeda2012PRL}, which splits $\sigma_Y$ into an entropic glass term ($\sim\rho k_BT$) and an elastic contact term. Combining both branches gives the yield stress at all $\mathrm{Pe}$,
\begin{equation}
{\sigma_Y=\frac{k_BT}{a_0^3}\,\frac{(\phi-\phi_G)_+^{\alpha_G}}{(\phi_J-\phi)_+^{\delta_G}+s_G^{\delta_G}}+c_J\,(\phi-\phi_J)_+^{\alpha_J},}
\label{eq:unified}
\end{equation}
with reference diameter $a_0=2R_0$, $(y)_+=\max(y,0)$, glass onset $\phi_G(\mathrm{Pe},\Lambda)=\phi_J^{\mathrm{ath}}(\Lambda)+\Delta\phi_G(\mathrm{Pe})$ and jamming onset $\phi_J(\mathrm{Pe},\Lambda)=\phi_J^{\mathrm{ath}}(\Lambda)+\Delta\phi_J(\mathrm{Pe})$, where $\Delta\phi_G$ and $\Delta\phi_J$ are the onset shifts relative to $\phi_J^{\mathrm{ath}}(\Lambda)$. The glass branch rises from $\phi_G$ with exponent $\alpha_G$ and grows toward $\phi_J$ with exponent $\delta_G$, with the divergence at $\phi_J$ cut off at a width $s_G$. The contact branch rises from $\phi_J$ with amplitude $c_J$ and exponent $\alpha_J$. 

At each Pe, the yield stresses of mixtures with different $\Lambda$ collapse onto one curve against $x$, and yield stresses measured independently by Wiese \textit{et~al.}~\cite{Wiese2023PRL} for a bidisperse active system, with $\Lambda=0.172$ and hence $\phi_J^{\mathrm{ath}}=0.648$, fall onto the same curves at $\mathrm{Pe}=0$, $1$, $3$ and $10$ without vertical rescaling (Fig.~\ref{fig5}(e)). Fitting Eq.~\eqref{eq:unified} to these curves gives the onset shifts $\Delta\phi_G(\mathrm{Pe})$ and $\Delta\phi_J(\mathrm{Pe})$ in Fig.~\ref{fig5}(f) (Appendix~\ref{app:fits}). At small Pe the two onsets are distinct, with $\Delta\phi_G<0$ and $\Delta\phi_J>0$, and the yield stress first appears at the glass onset, below athermal jamming. As Pe increases, $\Delta\phi_G$ rises from negative to positive values and the gap $\Delta\phi_J-\Delta\phi_G$ closes. Activity thus pushes the glass onset toward the jamming onset. The glass onset reaches athermal jamming, $\Delta\phi_G(\mathrm{Pe}_c)=0$, at the crossover P\'eclet number $\mathrm{Pe}_c\approx 4$ (Supplemental Material~\cite{SI2026}, Table~S2), and well above $\mathrm{Pe}_c$, at $\mathrm{Pe}=10$ and $15$, the two onsets merge, as illustrated in Fig.~\ref{fig5}(a) and studied quantitatively in the next section.

\begin{figure*}[!t]
 \centering
 \includegraphics[width=\linewidth]{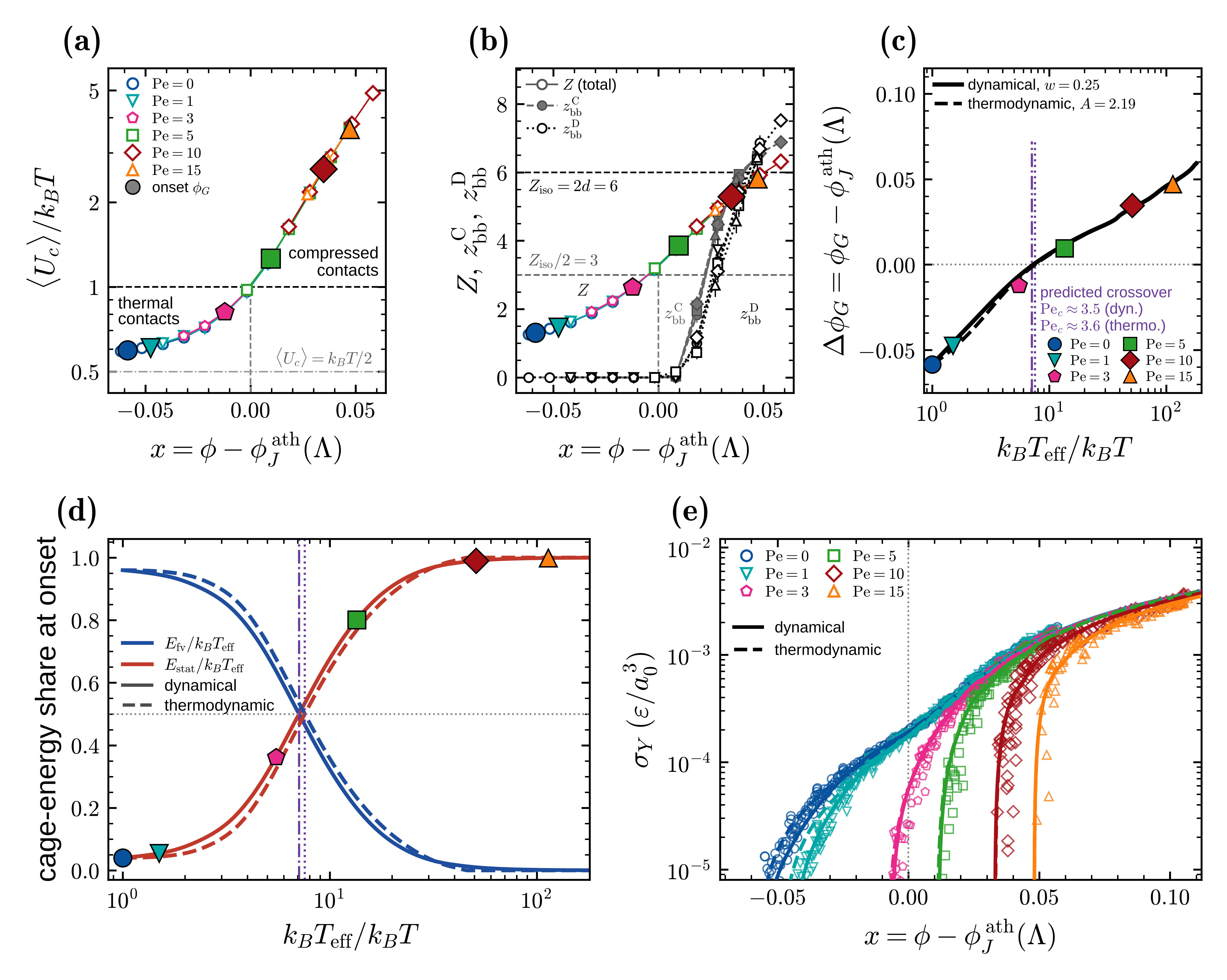}
 \caption{\textbf{Shear-free master curves and the microscopic cage-energy theory of the yield onset and the yield stress.} (a)~Mean elastic energy per contact $\langle U_c\rangle/k_BT$ and (b)~mean contact number $Z$ (colored open symbols, solid lines) together with the backbone coordination numbers $z_{\mathrm{bb}}^{\mathrm{C}}$ (strict-overlap contact counting, grey filled symbols, dashed lines) and $z_{\mathrm{bb}}^{\mathrm{D}}$ (Donev hemisphere rule with a $1.02$ cutoff, black open symbols, dotted lines) of the pre-shear configurations of the 26 mixtures against $x=\phi-\phi_J^{\mathrm{ath}}(\Lambda)$ for $\mathrm{Pe}=0$--$15$. Large filled symbols mark the glass onset on $\langle U_c\rangle/k_BT$ and $Z$. Horizontal dashed lines mark $\langle U_c\rangle=k_BT$ in (a) and $Z_{\mathrm{iso}}=2d=6$ and $Z_{\mathrm{iso}}/2=3$ in (b). The vertical dashed line marks $x=0$, and the dash-dotted line in (a) marks $k_BT/2$. (c)~Glass-onset shift $\Delta\phi_G=\phi_G-\phi_J^{\mathrm{ath}}(\Lambda)$ versus $k_BT_{\mathrm{eff}}/k_BT$. Filled symbols with error bars, onsets from the fit of Eq.~\eqref{eq:unified} (Table~\ref{tab:params}). Curves, onset of the cage-energy balance, Eq.~\eqref{eq:cage}, evaluated with the dynamical form $E_{\mathrm{fv}}^{\mathrm{dyn}}$, Eq.~\eqref{eq:efvdyn} (solid, $w=0.25$), and the thermodynamic form $E_{\mathrm{fv}}^{\mathrm{th}}$, Eq.~\eqref{eq:efvth} (dashed, $A=2.19$), with $s_{\mathrm{fv}}$, $c_Y$ and $E_\times$ fitted to the yield stresses in (e). The dotted line marks $\Delta\phi_G=0$. (d)~Entropic share $E_{\mathrm{fv}}/k_BT_{\mathrm{eff}}$ and compressed-contact share $E_{\mathrm{stat}}/k_BT_{\mathrm{eff}}$ of the fluctuation energy along the onset of Eq.~\eqref{eq:cage} for both forms (solid, dynamical; dashed, thermodynamic), with symbols marking the compressed-contact share at the predicted onset for each $\mathrm{Pe}$ (dynamical form). In (c) and (d) the vertical dash-dotted and dotted lines mark the predicted crossover, $\mathrm{Pe}_c\approx3.5$ (dynamical) and $3.6$ (thermodynamic), where $E_{\mathrm{fv}}=E_{\mathrm{stat}}$. (e)~Yield stress $\sigma_Y$ versus $x=\phi-\phi_J^{\mathrm{ath}}(\Lambda)$ for the 26 mixtures at $\mathrm{Pe}=0$--$15$ (open symbols) and the constitutive law, Eq.~\eqref{eq:constitutive}, with $E_{\mathrm{fv}}^{\mathrm{dyn}}$ (solid) and $E_{\mathrm{fv}}^{\mathrm{th}}$ (dashed) curves, with the dotted line marking $x=0$.}
 \label{fig6}
\end{figure*}

\subsection{\texorpdfstring{A cage-energy balance carries yield onset from glass to jamming}{A cage-energy balance carries yield onset from glass to jamming}}
\label{sec:activity}

To understand why the size distribution and activity act independently, we examine what each of them changes at the particle level. 

Two restoring mechanisms act on a particle to resist its fluctuation. With thermal contacts, particles are caged before they press on each other, and the cage is held by free volume; with compressed contacts, the network is held by the elastic energy stored in statically loaded contacts~\cite{Ikeda2012PRL,Ikeda2013,Mandal2020,Morse2021}. Both resist the same fluctuations composed of a thermal and an active part:
\begin{equation}
{k_BT_{\mathrm{eff}}=k_BT\!\left(1+\frac{\mathrm{Pe}^2}{2}\right),}
\label{eq:teff}
\end{equation}
where the active part is estimated by the work done by the self-propulsion force over a persistence length (Appendix~\ref{app:fvfb}). 
We take the yield onset to be the density at which the two restoring energies added together balance $k_BT_{\mathrm{eff}}$:
\begin{equation}
{E_{\mathrm{fv}}+E_{\mathrm{stat}}=k_BT_{\mathrm{eff}}.}
\label{eq:cage}
\end{equation}
Here $E_{\mathrm{fv}}$ is the free-volume cage energy and $E_{\mathrm{stat}}$ the elastic energy stored in statically compressed contacts (Appendix~\ref{app:fvfb}), both per degree of freedom. The two energies and their balance are sketched in Fig.~\ref{figE1}. Beyond the onset, the residual energy $\Delta E_{\mathrm{cage}}=[E_{\mathrm{fv}}+E_{\mathrm{stat}}-k_BT_{\mathrm{eff}}]_+$ can be used to estimate the yield stress.  A particle yields when the work done by the shear force $f=\sigma_Ya_0^2$ reaches a fixed fraction $c_0$ of $\Delta E_{\mathrm{cage}}$. This work has two parts. The particle is pushed out of its cage at nearly constant force over the escape length $\ell_0$, which costs $f\ell_0$. The compressed surroundings are loaded elastically, with the force rising linearly with the displacement up to $f$, which costs $f^2/(2k_{\mathrm{eff}})$, where $k_{\mathrm{eff}}$ is the effective stiffness of the surroundings. The work balance $f\ell_0+f^2/(2k_{\mathrm{eff}})=c_0\Delta E_{\mathrm{cage}}$ gives
\begin{equation}
{\sigma_Y(x,k_BT,\mathrm{Pe})=2c_YE_\times\Bigl[\sqrt{1+\Delta E_{\mathrm{cage}}/E_\times}-1\Bigr],}
\label{eq:constitutive}
\end{equation}
where  $c_Y=c_0/(a_0^2\ell_0)$ and $E_\times=k_{\mathrm{eff}}\ell_0^2/(2c_0)$. At fixed $k_BT$, the fluctuation $k_BT_{\mathrm{eff}}$ depends only on $\mathrm{Pe}$, and we now look into $E_{\mathrm{fv}}$ and $E_{\mathrm{stat}}$. 

The compressed-contact energy per particle is given by the mean elastic energy per contact $\langle U_c\rangle$ and mean contact number $Z$ per particle. We find that the contact number $Z$ and the mean energy per contact $\langle U_c\rangle$ are insensitive to activity and are controlled mainly by the distance $x=\phi-\phi_J^{\mathrm{ath}}(\Lambda)$ from athermal jamming (Fig.~\ref{fig6}(a,b)). There is some residual dependence on $\Lambda$ at fixed $x$ that we will discuss later (Supplemental Material~\cite{SI2026}, Sec.~IV and Fig.~S5).  For a single contact under a static compressive load $f_{\mathrm{stat}}$, we define its dimensionless strength as $u=f_{\mathrm{stat}}/\sqrt{k\,k_BT}$, with $k\equiv2\varepsilon/(R_i+R_j)^2$ the contact stiffness and thus $\sqrt{kk_BT}$ the thermal contact force. For a Boltzmann-distributed overlap, the mean energy of such a contact is $\langle U_c\rangle/k_BT=\tfrac12[1+u^2+u\,\varphi(u)/\Phi(u)]$, with $\varphi$ and $\Phi$ the standard normal density and cumulative distribution function (Appendix~\ref{app:fvfb}). Inverting the master curve $\langle U_c\rangle(x)$ for this relation gives $u(x)$. Then, for a particle with on average $Z(x)$ contacts, the mean static compressed-contact energy is 
\begin{equation}
{E_{\mathrm{stat}}(x)=\frac{F_{\mathrm{stat}}(x)^2}{2k}=\frac12\bigl[Z(x)\,u(x)\bigr]^2k_BT,}
\label{eq:estat}
\end{equation}
where $F_{\mathrm{stat}}(x)=Z(x)\,u(x)\sqrt{k\,k_BT}$.
Unlike a contact force that includes unloaded thermal collisions, $F_{\mathrm{stat}}$ counts only the static compression. Thus $E_{\mathrm{stat}}$ is only $0.04\,k_BT$ at the passive glass onset and supplies essentially all of $k_BT_{\mathrm{eff}}$ at $\mathrm{Pe}=15$ (Table~\ref{tab:fvfb}).

The free-volume energy, however, is influenced by both polydispersity and activity. Soft spheres fluctuating at the energy $k_BT_{\mathrm{eff}}$ behave as hard spheres with the Barker--Henderson diameter $d_{\mathrm{BH}}(k_BT_{\mathrm{eff}})$, so their effective packing fraction is $\phi_{\mathrm{eff}}(x,k_BT_{\mathrm{eff}})=(\phi_J^{\mathrm{ath}}+x)\,[d_{\mathrm{BH}}(k_BT_{\mathrm{eff}})/r^0_{ij}]^3$, with $r^0_{ij}$ the contact distance of a pair~\cite{BarkerHenderson1967,Andersen1971,Berthier2009,Xu2009PRL,Schmiedeberg2011}. In three-dimensional free-volume cell theory the particle rattles in a cage whose linear size scales with the gap $\delta_{\mathrm{fv}}=(\phi_J^{\mathrm{ath}}-\phi_{\mathrm{eff}})_+$
\cite{Kirkwood1950,SalsburgWood1962,BritoWyart2006}. The barrier that holds the particle in this cage grows as the gap $\delta_{\mathrm{fv}}$, influenced only by $x$ and $\mathrm{Pe}$, closes (see Appendix~\ref{app:fvfb} for its weak residual dependence on $\Lambda$). 
Its form, though, depends on which of the two common pictures of the glass transition is used. 
In the dynamical picture, the barrier has two parts: a local barrier for the particle's hop out of its cage and a collective part from the elastic displacement of the surrounding particles. Near jamming the localization length of the cage shrinks as the square of the gap, so the cage spring constant, and with it the collective barrier, grows as $k_BT\,\delta_{\mathrm{fv}}^{-4}$, while the local barrier grows only as $\delta_{\mathrm{fv}}^{-2}$~\cite{Mirigian2014}. This gives
\begin{equation}
E_{\mathrm{fv}}^{\mathrm{dyn}}=k_BTE_0\left[w\frac{\delta^2_c}{\delta^2_{\mathrm{fv}}+s_{\mathrm{fv}}^2}+(1-w)\frac{\delta^4_c}{\delta^4_{\mathrm{fv}}+s_{\mathrm{fv}}^4}\right],
\label{eq:efvdyn}
\end{equation}
where $s_\mathrm{fv}$ is a fitted cap to prevent the barrier from diverging when $\delta_{\mathrm{fv}}\rightarrow0$. The passive gap $\delta_c=\phi_J^{\mathrm{ath}}-[\phi_J^{\mathrm{ath}}+\Delta\phi_G(0)]\,[d_{\mathrm{BH}}(k_BT)/r^0_{ij}]^3$ is the gap for passive systems at temperature $T$ and the yielding onset $\phi_J^{\mathrm{ath}}+\Delta\phi_G(0)$. $E_0$ is the prefactor anchored by the energy balance constraint Eq.~\eqref{eq:cage} at the passive onset when $\delta_{\mathrm{fv}} = \delta_c$. 
In the thermodynamic picture the barrier is the free energy of the caged state, set by the entropy a particle loses as the cage tightens:
\begin{equation}
E_{\mathrm{fv}}^{\mathrm{th}}=k_BT\left[E_0+A\ln\frac{\delta^3_c}{\delta_{\mathrm{fv}}^3+ s_{\mathrm{fv}}^3}\right],
\label{eq:efvth}
\end{equation}
where the argument of the logarithm is the capped free volume. For a single particle with a free volume, $A$ should be $1$; but we treat $A$ as a fitted parameter as multiple particles might share free volume cooperatively. $E_0$ and $\delta_c$ have the same role as in the dynamical form.  Both forms have two free parameters $(w, s_\mathrm{fv})$ or $(A, s_\mathrm{fv})$. Inserting each form into Eq.~\eqref{eq:constitutive}, with two further free parameters $c_Y$ and $E_\times$, we can fit the $\sigma_Y$ data as in Fig.~\ref{fig6}(e).  Notably, with both forms of $E_\mathrm{fv}$, only four free parameters describe the yield stresses nearly as well as the 21 parameters of the empirical form, Eq.~\eqref{eq:unified}, in Fig.~\ref{fig5}(e). Then, we can use Eq.~\eqref{eq:cage}  and the fitted parameters to get the yield onset $\Delta\phi_G$  for different $\mathrm{Pe}$ as shown in Fig.~\ref{fig6}(c). At each onset, the shares of $E_\mathrm{stat}$ and $E_\mathrm{fv}$ in the cage energy are also plotted in Fig.~\ref{fig6}(d), showing the clear transition from the free-volume energy to compressed-contact energy as $\mathrm{Pe}$ increases, with the intersection giving the predicted crossover at $\mathrm{Pe}_c\approx3.5$ (dynamical) and $3.6$ (thermodynamic), also the zero crossing of the $\Delta\phi_G$ (Fig.~\ref{fig6}(c)). The deviation from the previous $\mathrm{Pe}_c\approx 4$ estimation is mainly due to the different $\Delta\phi_G$ values obtained from Eq.~\eqref{eq:unified} and the theory (Table~\ref{tab:fvfb}).  However, the data cannot distinguish these two forms of $E_\mathrm{fv}$, as they are only significantly different when $\delta_{\mathrm{fv}}$ is large, which lies in the $\mathrm{Pe}\gtrsim5$ regime where $E_\mathrm{stat}$ dominates [Fig.~\ref{fig6}(d) and Supplemental Material~\cite{SI2026}, Fig.~S6]. Wherever only one version of $E_{\mathrm{fv}}$  is shown for clarity, it corresponds to $E^{\mathrm{dyn}}_{\mathrm{fv}}$.

In summary, polydispersity influences the steady shear rheology by changing the caging energy $E_{\mathrm{cage}}\equiv E_\mathrm{stat}+E_\mathrm{fv}$ 
through $x\equiv \phi-\phi_J^{\mathrm{ath}}$, with the residual $\Lambda$ dependence mainly in $E_\mathrm{stat}$ which dominates at high $\mathrm{Pe}$. This partly explains why the residual $\Lambda$ dependence of $\Delta\phi_G$ increases with $\mathrm{Pe}$ (Supplemental Material~\cite{SI2026}, Figs.~S4 and~S5). Activity, in contrast, mainly influences the fluctuation $k_BT_\mathrm{eff}$, and affects $E_\mathrm{cage}$ significantly only at low $x$ and low $\mathrm{Pe}$, where $E_\mathrm{fv}$ dominates.

\section{Discussion}
\label{sec:discussion}
Polydispersity in dense active systems has been studied before~\cite{Fily2014, Paoluzzi2022, Kumar2021}, but the glass and jamming transitions were characterized only descriptively, through measured dynamics and structure, without a picture from which the rigidity transitions and the steady-shear rheology of a given size distribution could be predicted. Our results provide such a picture, together with its physical explanation. For weak to intermediate polydispersity, $0.17\le\Lambda\le0.54$ here, and moderate activity, $\mathrm{Pe}\le15$, the dependence of the steady-shear rheology on the size distribution is captured by the athermal jamming density alone. Once the packing fraction is measured from $\phi_J^{\mathrm{ath}}(\Lambda)=0.6359+0.070\,\Lambda$, mixtures with different size distributions share the same shear stresses, yield stresses and onsets, and the cage-energy balance explains why: the cage gap and the contact master curves depend on the packing fraction only through its distance from $\phi_J^{\mathrm{ath}}(\Lambda)$. Within this range, differences in size distribution between experiments, or between experiments and simulations, need not be modelled separately; they are removed by shifting the packing-fraction axis by $\phi_J^{\mathrm{ath}}(\Lambda)$. In many living and synthetic active systems, from cells~\cite{Puliafito2012, Gompper2025} to self-propelled droplets~\cite{Hokmabad2022}, the size dispersion comes from moderate variations between otherwise similar units, so this picture should apply widely. Within this picture, the composition-driven solid-fluid-solid re-entrance at fixed $\phi$ and $\mathrm{Pe}$ follows from the non-monotonic dependence of $\Lambda$ on composition, which shifts  $\phi_J^{\mathrm{ath}}(\Lambda)$ non-monotonically. Mechanistically, the re-entrance originates from the non-monotonic packing efficiency of the mixture, as a purely geometric effect, measured by  $\phi_J^{\mathrm{ath}}(\Lambda)$. At $\mathrm{Pe}>\mathrm{Pe}_c$, this switches the load-bearing backbone between the large and small particles; and at $\mathrm{Pe}<\mathrm{Pe}_c$, it changes the free-volume gap, and hence the cage size.  

This picture has limits. The collapse is not exact: a residual dependence of the onset shifts on $\Lambda$ remains, and it grows with Pe (Supplemental Material~\cite{SI2026}, Sec.~IV and Fig.~S4). For very wide size distributions at high Pe, the effect of polydispersity can therefore no longer be absorbed cleanly into a shift of the packing-fraction axis. Moreover, we identify the glass and jamming transitions from steady-shear rheology, through the onset of the yield stress and of its compressed-contact branch. Transitions identified from relaxation dynamics may differ. Size-resolved dynamics, in which the largest particles arrest first while the smallest keep moving~\cite{Zaccarelli2015, Heckendorf2017, Pihlajamaa2023}, enter relaxation more directly than they enter the yield stress, so a dynamical glass transition may depend on the size distribution in a way that does not reduce as cleanly to a shift of $\phi_J^{\mathrm{ath}}(\Lambda)$.

\section*{Data availability}
The processed data underlying all figures and tables of our work, together with the analysis and figure scripts, are publicly available at \url{https://github.com/amirshee93/polydispersity-yield-threshold} and archived on Zenodo~\cite{Shee2026Zenodo} at \url{https://doi.org/10.5281/zenodo.25374131}. The repository also contains the simulation scripts for the initialization of the mixtures, for the zero-shear simulations and for the athermal jamming calculations. All model parameters are listed in Appendix~\ref{app:methods_main} and the Supplemental Material~\cite{SI2026}. The simulations were performed with the open-source package HOOMD-blue~\cite{Anderson2020}.

\section*{Acknowledgements}
We gratefully acknowledge the Vermont Advanced Computing Cluster (VACC) at the University of Vermont for computational resources.

\medskip

\section*{Author Contributions}
A.S. and H.Y. designed the research. A.S. performed simulations and analysis. A.S. and H.Y. interpreted the results and wrote the manuscript. H.Y. supervised the project.

\section*{Competing interests}
The authors declare no competing interests.

\providecommand{\bibpreamble}{}
\appendix
\section{Model and simulation methods}
\label{app:methods_main}

\paragraph{Model.}
Particles interact through a truncated repulsive Morse potential with contact distance $r^{0}_{ij}=R_i+R_j$, pair repulsion energy $\varepsilon$ at full overlap and inverse range $\lambda_{\mathrm{M}}=0.01$, for which the repulsion is nearly harmonic: \begin{equation}
U(r_{ij}) = U_0\left[e^{-2{\lambda_{\mathrm{M}}}(r_{ij}-r_0)} - 2e^{-{\lambda_{\mathrm{M}}}(r_{ij}-r_0)}\right],
\label{eq:morse}
\end{equation}
truncated at the minimum and shifted, $U_{\mathrm{rep}}(r)=U(r)+U_0$ for $r<r_0$ and $0$ otherwise (with $r_0\equiv r^{0}_{ij}$). The prefactor
\begin{equation}
U_0(r_0)=\frac{\varepsilon}{\left(e^{{\lambda_{\mathrm{M}}} r_0}-1\right)^{2}}
\label{eq:U0}
\end{equation}
gives $U_{\mathrm{rep}}(0)=\varepsilon$ for all pairs. For $\lambda_{\mathrm{M}}r_0\ll1$, $U_{\mathrm{rep}}\approx\tfrac12kh^2$ with overlap $h=r_0-r_{ij}$ and contact stiffness $k=2\varepsilon/r_0^{2}$, which we use for the contact energy $U_c$. Species radii are $(R_A,R_B,R_C,R_D)=(1,\sqrt{2},\beta,\sqrt{2}\beta)R_{\rm S}$, so the two groups are fully separated in size only for $\beta>\sqrt{2}$. We fix $\alpha R_{\rm S}^3 + (1-\alpha)(\beta R_{\rm S})^3 = R_0^3$, with $R_0=0.5$, which sets the mean particle volume to $\tfrac{1+2\sqrt{2}}{2}\,\tfrac{4}{3}\pi R_0^3\approx a_0^3$ for every mixture, so that
\bea
R_{\rm S}(\alpha,\beta)=\frac{R_0}{\left[\alpha+(1-\alpha)\beta^3\right]^{1/3}}\,.
\label{eq:radii}
\eea
Number fractions are $f_A=f_B=\alpha/2$ and $f_C=f_D=(1-\alpha)/2$, the cubic box length is $L_{\mathrm{box}}=\bigl(\phi^{-1}\sum_{k}N_k\,\tfrac{4}{3}\pi R_k^3\bigr)^{1/3}$, and $\beta\le2$ so the largest particles span less than a third of the box at $N=1000$ and less than a sixth at $N=8000$.
All particles follow overdamped ABP dynamics with identical propulsion speed $v_0$~\cite{Wiese2023PRL, Shee2025},
\bea
\dot{\rv}_i &=& v_0 \nv_i + \mu \Fv_i + \sqrt{2D_t}\,\boldsymbol{\xi}_i(t) + \dot{\gamma}\,y_i\,\boldsymbol{e}_x,\\
\dot{\nv}_i &=& \sqrt{2D_r}\,\nv_i\times\boldsymbol{\nu}_i(t),
\eea
where $\rv_i$ is the position, $\nv_i$ the unit orientation, $\Fv_i$ the interparticle force, $\mu$ the mobility and $y_i$ the gradient coordinate of particle $i$, $\boldsymbol{e}_x$ the flow direction, and $\boldsymbol{\xi}_i(t)$ and $\boldsymbol{\nu}_i(t)$ independent unit Gaussian white noises. The translational diffusion coefficient is $D_t=\mu k_BT$, and $D_r=3D_t/a_0^2$ with $a_0=2R_0$. Activity is set by ${\rm Pe}=v_0/(a_0 D_r)=0$--$15$, so that $v_0=3\times10^{-4}\,\mathrm{Pe}$ for $\mu=1$ ($\mathrm{Pe}=10$ unless stated).
Reduced units: length $a_0=2R_0=1$, energy $\varepsilon$, time $\tau_0=\gamma_0 a_0^{2}/\varepsilon$ with friction coefficient $\gamma_0=1/\mu$. Stresses are in units of $\varepsilon/a_0^{3}$.
Parameters: $k_BT=10^{-4}$, time step $\Delta t=0.01\,\tau_0$, $N=1000$ unless stated ($N=8000$ in Fig.~S1(d--f)), with hydrodynamic interactions neglected.

\paragraph{Simulation and shear protocol.}
Equations of motion are integrated in HOOMD-blue~\cite{Anderson2020}.
Particles are placed at random in a cubic box sized to the target $\phi$ and evolved for $1000\,\tau_0$ at the state-point activity without shear. These pre-shear configurations start the sheared simulations and enter the contact-network analysis. Their dependence on preparation time is discussed under Preparation below. Simple shear, $\vs^i=(\dot\gamma y_i,0,0)$, is imposed with Lees--Edwards boundary conditions~\cite{Lees1972, Allen2017} at $\dot\gamma=10^{-6},10^{-5},10^{-4},10^{-3},10^{-2}$.
Each simulation lasts $10/\dot\gamma$. The first $5/\dot\gamma$ are discarded, after which the stress is stationary: splitting the averaging window into halves changes the mean stress by a median of $3.8\%$, with no systematic drift. The stress is recorded $10^4$ times and the configuration $100$ times per simulation. 

\paragraph{Stress and skewness.}
The shear stress is $\sigma_{xy}=-P_{xy}$, the $xy$ component of the HOOMD-blue pressure tensor $P$. PDFs (Figs.~\ref*{fig2}(a,b), \ref{fig4}(a,b)) are Scott-bandwidth Gaussian kernel estimates at $\dot\gamma=10^{-6}$, realizations concatenated and folded onto $|\sigma_{xy}|$. The skewness is
\begin{equation}
\mathcal{S}_{\sigma}
=
\frac{\langle (\Delta |\sigma_{xy}|)^{3}\rangle}
{\langle (\Delta |\sigma_{xy}|)^{2}\rangle^{3/2}},
\end{equation}
with $\Delta|\sigma_{xy}|=|\sigma_{xy}|-\langle|\sigma_{xy}|\rangle$, computed per realization.

\paragraph{Yield stress.}
Herschel--Bulkley fits~\cite{HerschelBulkley1926} $\langle\sigma_{xy}\rangle=\sigma_Y+K\dot{\gamma}^{n_{\mathrm{HB}}}$, with consistency $K$ and flow index $n_{\mathrm{HB}}$, over the five rates $\dot{\gamma}=10^{-6}$--$10^{-2}$ are accepted when the residual root-mean-square deviation divided by the mean stress is $\le5\%$ and $\sigma_Y\ge10^{-6}$. Otherwise the state is classified as fluid. A state enters if at least one realization has completed the shear at all five rates, and its yield stress then uses every completed realization. 

\emph{Published data.} The yield stresses of Wiese \textit{et~al.}~\cite{Wiese2023PRL} for bidisperse harmonic spheres at $k_BT=10^{-4}$ and $\mathrm{Pe}=0$, $1$, $3$ and $10$ were extracted from Fig.~5(b) of Ref.~\cite{Wiese2023PRL}. They are plotted in Fig.~\ref{fig5}(e) in matching stress units ($\varepsilon/a_0^3$) against $\phi-\phi_J^{\mathrm{ath}}$, with their reported jamming density $\phi_J^{\mathrm{ath}}=0.648$, which equals $\phi_J^{\mathrm{ath}}(\Lambda)$ at $\Lambda=0.172$, and without vertical rescaling.

\paragraph{Statistics.}
Sheared results are averaged over up to five independent realizations, each started from an independent initial state. Error bars are standard errors over realizations unless stated otherwise. Contact-network quantities average 25 pre-shear configurations (5 realizations at each of 5 shear rates).  The $N=8000$ states have one realization each and enter no yield-stress fit.

\paragraph{Preparation.}
Each system is prepared for $1000\,\tau_0$, about one third of $D_r^{-1}$ and one tenth of $a_0^2/D_t$. As is usual for dense glassy systems, the pre-shear configurations depend on the preparation time, and the static analyses, including $\phi_J^{\mathrm{ath}}$ and the coordinations, refer to $1000\,\tau_0$. The yield stresses are obtained from the stress averaged in the sheared steady state, after the first $5/\dot\gamma$ are discarded, not from these configurations.

\section{Contact networks and backbone}
\label{app:network}

Contact networks are built from the pre-shear configurations at the end of the $1000\,\tau_0$ preparation (Appendix~\ref{app:methods_main}). Two particles are in contact when
\begin{equation}
r_{ij} < r^{0}_{ij}, \qquad r^{0}_{ij} = R_i + R_j,
\label{eq:contact_def}
\end{equation}
that is, when the pair carries a nonzero repulsive force. Types A and B form the small group (S) and C and D the large group (L), with $N_S$ and $N_L$ particles. With $N_c^{SS}$, $N_c^{LL}$ and $N_c^{SL}$ the numbers of small--small, large--large and cross-group bonds, the coordinations are
\begin{equation}
\begin{aligned}
&Z\equiv z_{\mathrm{tot}} = \frac{2N_c}{N}, \quad
z_{SS} = \frac{2 N_c^{SS}}{N_S}, \quad
z_{LL} = \frac{2 N_c^{LL}}{N_L}.
\end{aligned}
\label{eq:coord}
\end{equation}
 Each $(\alpha,\beta)$ value averages 25 configurations, five realizations at each of the five shear rates.

The contact force is split between the species in the same way. With $F_{\mathrm{SS}}$, $F_{\mathrm{SL}}$ and $F_{\mathrm{LL}}$ the sums of the Morse pair-force magnitudes $|f_{ij}|$ over small--small, cross-group and large--large contacts of a configuration, and half of each cross-group contact assigned to each species,
\begin{equation}
F_{\mathrm{S}}=F_{\mathrm{SS}}+\tfrac12F_{\mathrm{SL}}, \qquad F_{\mathrm{L}}=F_{\mathrm{LL}}+\tfrac12F_{\mathrm{SL}}.
\label{eq:species}
\end{equation}
The small-particle share of the contact force, $F_{\mathrm{S}}/(F_{\mathrm{S}}+F_{\mathrm{L}})$ [Fig.~\ref{fig3}(c)], is the ratio of the configuration averages of $F_{\mathrm{S}}$ and $F_{\mathrm{S}}+F_{\mathrm{L}}$ at each $(\alpha,\beta)$. The species-resolved shear stresses $\sigma_{\mathrm{S}}=\sigma_{\mathrm{SS}}+\tfrac12\sigma_{\mathrm{SL}}$ and $\sigma_{\mathrm{L}}=\sigma_{\mathrm{LL}}+\tfrac12\sigma_{\mathrm{SL}}$ of the sheared states use the same split of the Morse pair virial, and their Herschel--Bulkley fits give $\sigma_{Y,\mathrm{S}}$ and $\sigma_{Y,\mathrm{L}}$ (Supplemental Material~\cite{SI2026}, Fig.~S2).

\begin{figure}[t]
\includegraphics[width=\columnwidth]{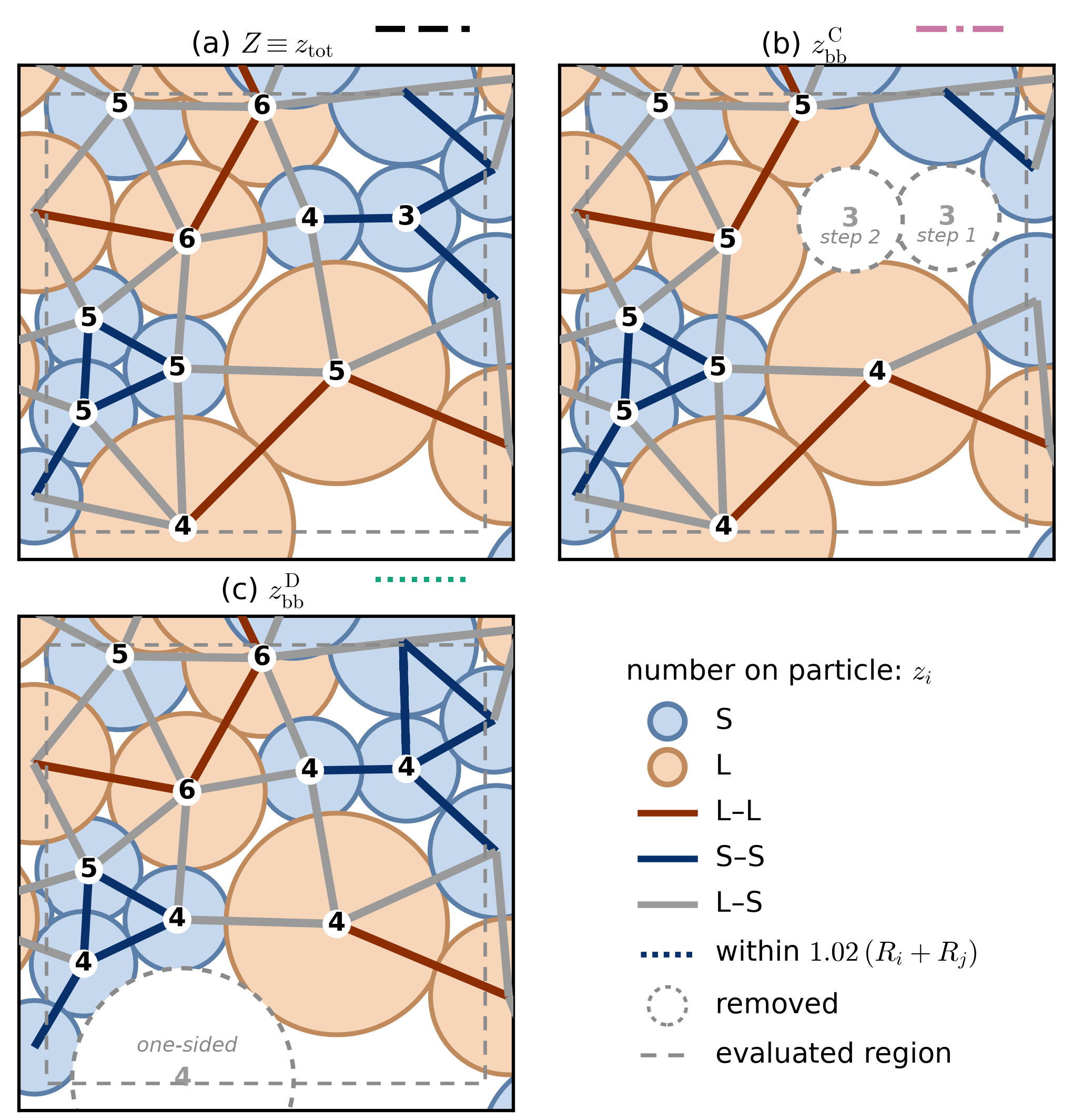}
\caption{Counting rules for the coordination numbers of Fig.~\ref{fig3}(b), shown on a two-dimensional sketch with the rules used in three dimensions. Small (S, blue) and large (L, orange) particles, with bonds colored as in Fig.~\ref{fig3}(a). Numbers give the contact number $z_i$ of each particle inside the evaluated region (dashed square). Particles outside it stand for the surrounding packing and are always kept. (a)~$Z\equiv z_{\mathrm{tot}}$ counts every pair with $r_{ij}<R_i+R_j$ [Eqs.~\eqref{eq:contact_def} and~\eqref{eq:coord}]. (b)~$z^{\mathrm{C}}_{\mathrm{bb}}$ uses the same contacts. Particles with $z_i<4$ are removed (dashed circles, $z_i$ at removal) and the test is repeated: the first removal leaves a neighbor with three contacts, which is removed in the second step. (c)~$z^{\mathrm{D}}_{\mathrm{bb}}$ counts contacts within $1.02(R_i+R_j)$ (dotted bond), which keeps both particles removed in (b). A particle is also removed when all its contacts lie in one hemisphere (a half-plane in the sketch). The line next to each title is the style of the corresponding $=6$ contour in Fig.~\ref{fig3}(b).}
\label{figB1}
\end{figure}

Backbone coordinations are computed after iterative rattler removal. For $z^{\mathrm{D}}_{\mathrm{bb}}$, particles with fewer than four contacts with non-rattlers or with all contacts in one hemisphere are removed, with contacts counted within $1.02(R_i+R_j)$~\cite{Donev2004}. With strict overlaps as the contact criterion, this rule removes all particles, so it is used qualitatively. For $z^{\mathrm{C}}_{\mathrm{bb}}$, a particle is kept only if it has at least four contacts with non-rattlers, $z_i\ge4$, where $z_i$ is the contact number of particle $i$, with $r_{ij}<R_i+R_j$. Figure~\ref{figB1} illustrates the three counts.

Fig.~\ref{fig6}(b) labels the backbone coordinations $z_{\mathrm{bb}}^{\mathrm{C}}$ and $z_{\mathrm{bb}}^{\mathrm{D}}$. Same-species wrapping percolation and the species-resolved contact networks are described in the Supplemental Material~\cite{SI2026}, Sec.~III.

\section{Athermal jamming density and the size-distribution parameter}
\label{app:lambda}
For each of the 125 mixtures, one pre-shear configuration ($\mathrm{Pe}=10$; $\phi=0.69$ for the composition grid and $0.71$ for the 26 mixtures of Figs.~\ref{fig4} and~\ref{fig5}) is rescaled affinely to a trial packing fraction and relaxed by FIRE energy minimization~\cite{Bitzek2006} with the same pair potential and no thermal or active forces. The state counts as jammed when the minimized energy per particle exceeds $10^{-14}\varepsilon$, and bisection in $\phi$ over $[0.58,0.76]$ locates $\phi_J^{\mathrm{ath}}$ to within $2\times10^{-5}$. Across them $\phi_J^{\mathrm{ath}}=0.6359+0.070\,\Lambda$, with a root-mean-square deviation of $0.0014$. Leaving the weight of the skewness term free, $\phi_J^{\mathrm{ath}}=a+b(\delta+k_s\mathcal{S}_R\delta^2)$, gives $k_s\approx0.9$. The ratio of $k_s$  is about $1.3$ in the random-close-packing relation in~\cite{desmond2014influence}. We choose $k_s=1$ in the definition of $\Lambda$. 

\section{Yield-stress fits}
\label{app:fits}

A state enters the yield-stress fits if at least one realization has completed the shear at all five rates, and its yield stress then uses every completed realization (Appendix~\ref{app:methods_main}).

\emph{Joint fit.} We assume that the scaling laws of both branches are universal: the jamming exponent is fixed at $\alpha_J=1.04$ from Ref.~\cite{Wiese2023PRL} for all Pe, and a single glass exponent $\alpha_G$ is shared by $\mathrm{Pe}=0$--$5$. The growth exponent $\delta_G$, which reflects the closing of free volume near jamming, and the cutoff width $s_G$, set by the thermal overlap of the soft particles, which activity barely changes, are also common to all Pe. The jamming branch amplitude $c_J$ is fitted at each Pe. Eq.~\eqref{eq:unified} is fitted to the yielding states at all six Pe of the 26 mixtures and to the points of Wiese \textit{et~al.}~\cite{Wiese2023PRL} entered as a further mixture with $\Lambda=0.172$, with $k_BT=10^{-4}\,\varepsilon$ fixed. At $\mathrm{Pe}=5$ the two onsets remain distinct, whereas at $\mathrm{Pe}=10$ and $15$ a fit with a common exponent and separate onsets places them together, so a single onset, $\Delta\phi_G=\Delta\phi_J$, is fitted there, with its own exponent $\alpha_{\mathrm{on}}$ in place of $\alpha_G$. The first term of Eq.~\eqref{eq:unified} then no longer describes thermal caging but the rise of $\sigma_Y$ from this onset. The fit minimizes $\chi^2=\sum_i[(\sigma_{Y,i}-\sigma_Y^{\mathrm{fit}})/\epsilon_i]^2$ over the yielding states, with $\epsilon_i$ the standard error of $\sigma_{Y,i}$ and a $10\%$ relative error for the points of Wiese \textit{et~al.} At each Pe the fitted parameters are thus the onset shifts, $c_J$ and, at $\mathrm{Pe}=10$ and $15$, $\alpha_{\mathrm{on}}$; all values are listed in Table~\ref{tab:params}.

\begin{table}[!t]

\caption{Parameters of Eq.~\eqref{eq:unified} at each Pe: contact amplitude $c_J$ (in $\varepsilon/a_0^3$), glass onset $\Delta\phi_G$ and jamming onset $\Delta\phi_J$. The onset exponent is $\alpha_G$ at $\mathrm{Pe}=0$--$5$ and $\alpha_{\mathrm{on}}$ at $\mathrm{Pe}=10$ and $15$, where a single onset is fitted. The common parameters are $\delta_G=1.24$ and $s_G=0.0221$, with $\alpha_J=1.04$ and $k_BT=10^{-4}\,\varepsilon$ fixed. The joint fit also includes the points of Wiese \textit{et~al.} (Appendix~\ref{app:fits}). Onset uncertainties combine realization and mixture bootstraps.}
\label{tab:params}
\begin{tabular}{c c c c c}
\hline\hline
Pe & $\alpha_G$, $\alpha_{\mathrm{on}}$ & $c_J$ & $\Delta\phi_G$ & $\Delta\phi_J$\\
\hline
$0$  & $1.01$ & $0.035$ & $-0.0584\pm0.0010$ & $0.0408\pm0.0012$\\
$1$  & $1.01$ & $0.032$ & $-0.0475\pm0.0010$ & $0.0362\pm0.0010$\\
$3$  & $1.01$ & $0.025$ & $-0.0122\pm0.0016$ & $0.0206\pm0.0011$\\
$5$  & $1.01$ & $0.029$ & $0.0096\pm0.0010$ & $0.0175\pm0.0008$\\
$10$  & $0.69$ & $0.023$ & \multicolumn{2}{c}{$0.0347\pm0.0011$}\\
$15$  & $0.64$ & $0.023$ & \multicolumn{2}{c}{$0.0472\pm0.0026$}\\
\hline\hline
\end{tabular}
\end{table}

\section{Microscopic cage-energy theory}
\label{app:fvfb}

\begin{figure}[t]
\includegraphics[width=\columnwidth]{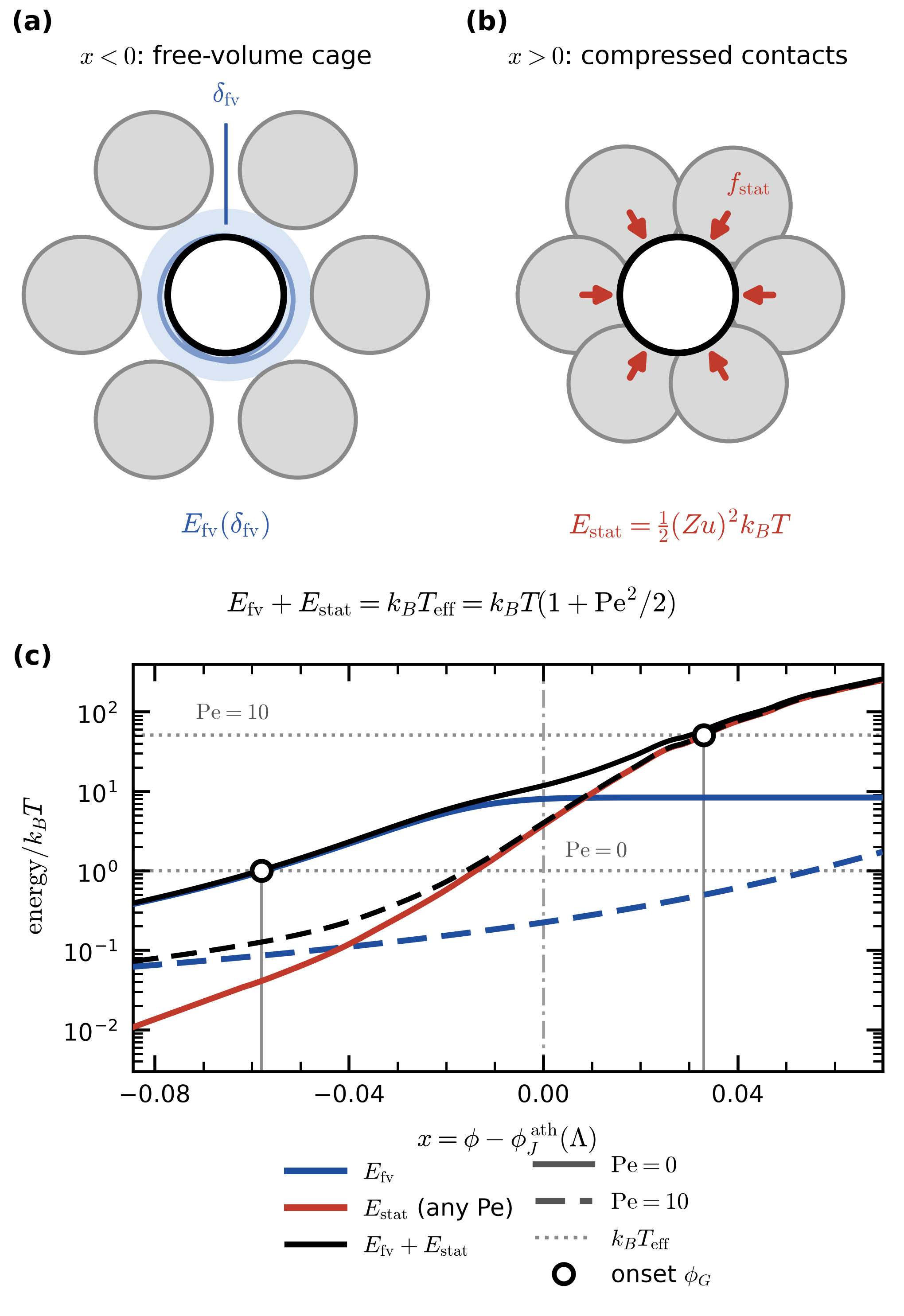}
\caption{Cage-energy balance of Eq.~\eqref{eq:cage}, sketched in two dimensions. (a)~Below athermal jamming ($x<0$) the tagged particle (white) rattles in a cage of neighbors held by free volume (shaded; outlines show displaced positions). The free-volume gap $\delta_{\mathrm{fv}}=(\phi_J^{\mathrm{ath}}-\phi_{\mathrm{eff}})_+$ sets $E_{\mathrm{fv}}$ [Eqs.~\eqref{eq:efvdyn} and~\eqref{eq:efvth}]. (b)~Above it ($x>0$) the neighbors overlap the particle, and the static contact forces $f_{\mathrm{stat}}$ store $E_{\mathrm{stat}}$, Eq.~\eqref{eq:estat}. The sketches are not to scale: $\delta_{\mathrm{fv}}$ is a distance in packing fraction, which the gap in (a) only illustrates. (c)~$E_{\mathrm{fv}}$ (blue), $E_{\mathrm{stat}}$ (red) and their sum (black) against $x$, with the dynamical form of $E_{\mathrm{fv}}$ and the parameters of this appendix, at $\mathrm{Pe}=0$ (solid) and $\mathrm{Pe}=10$ (dashed). Dotted lines mark $k_BT_{\mathrm{eff}}$, Eq.~\eqref{eq:teff}, circles mark the onsets of Eq.~\eqref{eq:cage}, $x=-0.058$ and $0.033$ (Table~\ref{tab:fvfb}), and the dash-dotted line marks $x=0$. $E_{\mathrm{stat}}$ does not depend on Pe, whereas $E_{\mathrm{fv}}$ falls with Pe through $\phi_{\mathrm{eff}}$, so the onset moves from the free-volume branch to the compressed-contact branch.}
\label{figE1}
\end{figure}

This appendix gives the ingredients of the cage-energy balance and the constitutive law of Sec.~\ref{sec:activity}. Activity enters through $k_BT_{\mathrm{eff}}=k_BT(1+\mathrm{Pe}^2/2)$, and the contact energies use the pre-shear master curves $Z(x)$ and $\langle U_c\rangle(x)$ of Fig.~\ref{fig6}(a,b), which do not depend on Pe. Figure~\ref{figE1} sketches the two restoring mechanisms and their balance.

\emph{Shear-free master curves.} The mean elastic energy per contact is $\langle U_c\rangle=2E_{\mathrm{pot}}/Z$, with $E_{\mathrm{pot}}$ the potential energy per particle and $Z$ the mean contact number. At fixed $\phi$ activity barely changes the structure, with $Z$ within $2.4\%$ and $E_{\mathrm{pot}}$ within $5\%$ of the passive values [Fig.~\ref{fig6}(a,b)].

\emph{Fluctuation energy.} 
For an overdamped active Brownian sphere in three dimensions, with mobility $\mu$, self-propulsion speed $v_0$ and reference diameter $a_0$, the diffusivities are $D_t=\mu k_BT$ and $D_r=3D_t/a_0^2$, and $\mathrm{Pe}=v_0/(a_0D_r)$. The propulsion force is $f_a=v_0/\mu=(3k_BT/a_0)\,\mathrm{Pe}$, and the persistence length is $\ell_p=v_0/(2D_r)=\tfrac12a_0\mathrm{Pe}$. The propulsion force does the work $f_a\ell_p=\tfrac32k_BT\,\mathrm{Pe}^2$ over one persistence length, which is $\tfrac12k_BT\,\mathrm{Pe}^2$ per spatial degree of freedom. Adding the independent thermal contribution $k_BT$ gives the fluctuation energy per degree of freedom, the active-plus-thermal energy $k_BT_{\mathrm{eff}}$ of Eq.~\eqref{eq:teff}, which is also the scale of the active diffusivity of a free particle~\cite{Pareek2026}.

An overdamped active Brownian sphere obeys $\dot{\rv}=\mu\Fv+v_0\nv+\sqrt{2D_t}\,\bm{\xi}$, with $\bm{\xi}$ a unit white noise and $\nv$ the orientation, which reorients with diffusivity $D_r$. In three dimensions $D_r=3D_t/a_0^2$. Over a time $t\gg D_r^{-1}$ the persistent propulsion adds the diffusivity $v_0^2/(6D_r)$ to $D_t=\mu k_BT$. Since $\mathrm{Pe}=v_0/(a_0D_r)$, this active diffusivity equals $\mu\,k_BT\,\mathrm{Pe}^2/2$. The long-time diffusion is therefore that of a passive particle at the energy $k_BT_{\mathrm{eff}}=k_BT(1+\mathrm{Pe}^2/2)$ per degree of freedom, Eq.~\eqref{eq:teff}. This agrees with the work of the propulsion force over a persistence length given above. Inside a cage the propulsion does not produce long-time diffusion, and $k_BT_{\mathrm{eff}}$ is the energy that the thermal and active fluctuations deliver to the cage.

\emph{Effective diameter and compressed-contact energy.} Below athermal jamming, soft spheres at $k_BT$ behave as hard spheres of an effective diameter $d_{\mathrm{BH}}$~\cite{BarkerHenderson1967,Andersen1971,Berthier2009,Xu2009PRL,Schmiedeberg2011}. For the harmonic limit of the Morse repulsion of Appendix~\ref{app:methods_main}, $U_{\mathrm{rep}}\approx\varepsilon(1-r/r^0_{ij})^2$, the Barker--Henderson diameter is
\begin{equation}
{\frac{d_{\mathrm{BH}}(k_BT)}{r^0_{ij}}=1-\int_0^1 e^{-\varepsilon s^2/k_BT}\,ds,}
\label{eq:dBH}
\end{equation}
which gives $d_{\mathrm{BH}}=0.991\,r^0_{ij}$ at $k_BT=10^{-4}\,\varepsilon$. For the nearly harmonic Morse repulsion of our model the integral is evaluated for the Morse repulsion, which changes $d_{\mathrm{BH}}$ by less than $10^{-4}\,r^0_{ij}$. A contact under a mean load $f_{\mathrm{stat}}$ has a Boltzmann-distributed overlap, $p(h)\propto\exp[-(\tfrac12kh^2-f_{\mathrm{stat}}h)/k_BT]$ for $h>0$, a Gaussian truncated at contact. With $u=f_{\mathrm{stat}}/\sqrt{k\,k_BT}$, its mean force and energy are
\begin{equation}
\begin{aligned}&\langle f_c\rangle=\sqrt{k\,k_BT}\left[u+\frac{\varphi(u)}{\Phi(u)}\right],\\ &\frac{\langle U_c\rangle}{k_BT}=\frac12\left[1+u^2+u\,\frac{\varphi(u)}{\Phi(u)}\right],\end{aligned}
\label{eq:contact}
\end{equation}
with $\varphi$ and $\Phi$ the standard normal density and distribution function. A purely thermal contact ($u=0$) carries $\sqrt{2/\pi}\,\sqrt{k\,k_BT}$ and stores $\tfrac12k_BT$, and a strongly loaded contact ($u\gg1$) carries the static load. The static load is not modelled: at each $x$, Eq.~\eqref{eq:contact} is solved for $u$ from the measured $\langle U_c\rangle(x)$. The static part of the contact force is $u\sqrt{k\,k_BT}$, which vanishes for an unloaded thermal contact, whereas $\langle f_c\rangle$ keeps the thermal collision force $\sqrt{2/\pi}\,\sqrt{k\,k_BT}$. Summing the static part over the $Z(x)$ contacts gives $F_{\mathrm{stat}}(x)=Z(x)\,u(x)\sqrt{k\,k_BT}$ and Eq.~\eqref{eq:estat}. A balance that instead uses $Z\langle f_c\rangle$ counts unloaded thermal collisions, so its contact energy is $0.67\,k_BT$ at the passive onset, whereas $E_{\mathrm{stat}}=0.04\,k_BT$ there. We interpolate $F_{\mathrm{stat}}(x)$ smoothly between the master-curve points and continue it exponentially below the lowest $x$ and linearly above the highest $x$.

\emph{Entropic free-volume energy.} The effective packing fraction is $\phi_{\mathrm{eff}}=(\phi_J^{\mathrm{ath}}+x)\,[d_{\mathrm{BH}}(k_BT_{\mathrm{eff}})/r^0_{ij}]^3$, since the soft particles overlap more easily when they fluctuate more strongly. The passive onset fixes the hard-sphere glass density $\phi_G^{\mathrm{HS}}(\Lambda)=[\phi_J^{\mathrm{ath}}(\Lambda)+\Delta\phi_G(0)]\,[d_{\mathrm{BH}}(k_BT)/r^0_{ij}]^3$, with the passive gap $\Delta\phi_G(0)$ independent of $\Lambda$, as the collapse in $x$ indicates. This gives $\phi_G^{\mathrm{HS}}=0.579$ and $0.599$ for $\Lambda=0.25$ and $0.54$, and the passive cage gap $\delta_c(k_BT)=\phi_J^{\mathrm{ath}}-\phi_G^{\mathrm{HS}}\approx0.0745$, nearly independent of $\Lambda$. The free-volume energy is then given by Eq.~\eqref{eq:efvdyn} or Eq.~\eqref{eq:efvth}, with $\delta_{\mathrm{fv}}=(\phi_J^{\mathrm{ath}}-\phi_{\mathrm{eff}})_+$ and the prefactor $E_0$ fixed so that Eq.~\eqref{eq:cage} holds at the passive onset, where $\delta_{\mathrm{fv}}=\delta_c$. Eq.~\eqref{eq:cage} gives the onsets of Table~\ref{tab:fvfb}, which change by at most $0.0004$, and the predicted $\mathrm{Pe}_c$ by less than $0.06$, over the range of $\Lambda$ studied.

\emph{Constitutive law.} Equation~\eqref{eq:constitutive}, with $\Delta E_{\mathrm{cage}}=[E_{\mathrm{fv}}+E_{\mathrm{stat}}-k_BT_{\mathrm{eff}}]_+$, is fitted to the yield stresses of the 26 mixtures at all six Pe, weighted by their Herschel--Bulkley standard errors. The dynamical form gives $w=0.25$, $s_{\mathrm{fv}}=0.043$, $c_Y=0.197\,a_0^{-3}$ and $E_\times=0.0019\,\varepsilon$, and the thermodynamic form gives $A=2.19$, $s_{\mathrm{fv}}=0.021$, $c_Y=0.195\,a_0^{-3}$ and $E_\times=0.0020\,\varepsilon$. The two forms describe the yield stresses equally well [Fig.~\ref{fig6}(e)].

\begin{table}[!t]
\caption{Cage-energy balance, Eq.~\eqref{eq:cage}, with the dynamical (dyn.) and thermodynamic (th.) forms of $E_{\mathrm{fv}}$, Eqs.~\eqref{eq:efvdyn} and~\eqref{eq:efvth}, with the parameters of Appendix~\ref{app:fvfb}, compared with the glass-onset shift $\Delta\phi_G$ fitted with Eq.~\eqref{eq:unified} (Table~\ref{tab:params}). The compressed-contact share is $E_{\mathrm{stat}}/k_BT_{\mathrm{eff}}$ at the onset of Eq.~\eqref{eq:cage}. At $\mathrm{Pe}=0$ both forms equal the fitted onset by construction.}
\label{tab:fvfb}
\resizebox{\columnwidth}{!}{
\begin{tabular}{c c c c c c c}
\hline\hline
 & & \multicolumn{2}{c}{cage-energy $\Delta\phi_G$} & & \multicolumn{2}{c}{$E_{\mathrm{stat}}/k_BT_{\mathrm{eff}}$}\\
Pe & $k_BT_{\mathrm{eff}}/k_BT$ & dyn. & th. & Eq.~\eqref{eq:unified} $\Delta\phi_G$ & dyn. & th.\\
\hline
$0$  & $1$    & $-0.0584$ & $-0.0584$ & $-0.0584\pm0.0010$ & $0.04$ & $0.04$\\
$1$  & $1.5$  & $-0.0457$ & $-0.0493$ & $-0.0475\pm0.0010$ & $0.05$ & $0.04$\\
$3$  & $5.5$  & $-0.0067$ & $-0.0078$ & $-0.0122\pm0.0016$ & $0.36$ & $0.32$\\
$5$  & $13.5$ & $\phantom{-}0.0115$ & $\phantom{-}0.0111$ & $\phantom{-}0.0096\pm0.0010$ & $0.80$ & $0.77$\\
$10$ & $51$   & $\phantom{-}0.0331$ & $\phantom{-}0.0332$ & $\phantom{-}0.0347\pm0.0011$ & $0.99$ & $1.00$\\
$15$ & $113.5$& $\phantom{-}0.0481$ & $\phantom{-}0.0481$ & $\phantom{-}0.0472\pm0.0026$ & $1.00$ & $1.00$\\
\hline\hline
\end{tabular}}
\end{table}

\FloatBarrier
\bibliography{reference}

\end{document}